\documentclass[pdflatex,sn-aps]{sn-jnl}
\usepackage{graphicx}%
\usepackage{multirow}%
\usepackage{amsmath,amssymb,amsfonts}%
\usepackage{amsthm}%
\usepackage{mathrsfs}%
\usepackage[title]{appendix}%
\usepackage{xcolor}%
\usepackage{textcomp}%
\usepackage{manyfoot}%
\usepackage{longtable}

\usepackage{booktabs}%
\usepackage{listings}%
\usepackage{physics}
\usepackage{siunitx}
\usepackage{lineno}
\theoremstyle{thmstyleone}%

\theoremstyle{thmstyletwo}%
\theoremstyle{thmstylethree}%
\begin{document}

\providecommand{\todo}[1]{\textbf{[TODO: #1]}}
\providecommand{\placeholder}[1]{\textbf{[REF: #1]}}

\title[Article Title]{Ultrabroadband optical amplifiers and tuneable ultraviolet generation in gas-filled  anti-resonant fibres}

\author[1]{\fnm{Abdelrahman} \sur{Almeghari}}
\author[2]{\fnm{Amir} \sur{Abdolvand}}
\author*[1]{\fnm{Federico} \sur{Belli}}\email{f.belli@hw.ac.uk}

\affil*[1]{\orgdiv{Institute of Photonics and Quantum Sciences}, \orgname{Heriot-Watt University}, \orgaddress{\city{Edinburgh}, \country{United Kingdom}}}

\affil[2]{\orgdiv{ASML Research}, \orgname{ASML}, \orgaddress{\city{Veldhoven}, \country{Netherlands}}}

\abstract{
Optical parametric amplifiers provide tunable femtosecond pulses within the spectral range supported by their nonlinear crystal. Here we show that a gas-filled anti-resonant hollow-core fibre, seeded by a coherent chirped supercontinuum, operates as a high-gain parametric amplifier tuned by gas pressure and pump--seed delay across an ultrabroad bandwidth. It reaches spectral gains of 46 dB and conversion efficiencies up to \SI{36}{\percent}, with output fluctuations close to those of the pump laser and repetition rates up to 1 MHz. With a 515 nm pump, the signal is tunable from 700 to 1400 nm and the ultraviolet idler from 307 to 430 nm, with sub-100 fs pulses obtained without external compression. A second configuration at 1030 nm extends the idler to 2020 nm and delivers signal and idler pulses as short as 28 fs and 37 fs. Gas-filled anti-resonant fibres thus provide a tunable parametric amplifier that operates at different pump wavelengths and covers the ultraviolet to the short-wave infrared.

}


\maketitle

\section{Introduction}
Optical parametric amplifiers (OPAs) are among the most versatile light sources in photonics, converting a fixed pump laser into tunable ultrashort pulses across spectral regions no laser gain medium can directly reach. Unlike laser sources, whose wavelength is fixed by gain material, OPAs derive their tunable parametric gain from phase-matching conditions. This flexibility has made them central across photochemistry, biophysics, and optical spectroscopy for more than three decades in disciplines where experiments are designed around the light source as much as around the sample \cite{cerullo_ultrafast_2003, Maiuri2020-qv, Prince2017-wb, Kukura2007-xs, Schreier2015-wm, Zigmantas2022-ki}. The parametric gain is provided by a nonlinear medium, most often a crystal, whose transparency, dispersion and damage threshold set the operating range. 
The dominant OPA technology still relies on bulk nonlinear crystals, including birefringently phase-matched and quasi-phase-matched materials, with mature crystal engineering and optical coating providing spectral control \cite{Dunn1999-qa, Dubietis1992-iu, manzoni_design_2016}. Dispersion-engineered multipass architectures have pushed this approach to a gain of 41 dB, with photon conversion efficiencies exceeding \SI{80}{\percent} \cite{Nagele2025-ai}. Multipass amplifiers have since reported small-signal gains of 80 dB \cite{Fayat2026, Kadriu2026}. Solid-core fibres extend the concept through longer interaction lengths and flexible dispersion engineering, enabling parametric gain via four-wave mixing (FWM) across broad spectral regions \cite{Stolen1982-ta, Russell2003-to, Chow2005-ta}, anti-Stokes emission reaching 432\,nm in solid-core photonic crystal fibre \cite{Yuan2013-as}, and wideband amplification for telecommunications \cite{Hansryd2002-ft}. Four-wave parametric amplification has been demonstrated in transparent bulk Kerr media \cite{Dubietis2007, Valtna2008}. A later extension, tunable from 0.5\,\textmu m to 2.2\,\textmu m, reached a conversion of 0.6\,\% at gigawatt pump peak power \cite{Vampa2018}. Supercontinuum-seeded crystal amplifiers pumped by fibre lasers reached 700--1500 nm tunability at 1 MHz two decades ago \cite{Andersen2006-opa}, and this architecture underpins many commercial sources \cite{Martin2024-lo}. In all of these, the operating range is set by the solid host, through its dispersion, its transparency, its thermal load at high average power \cite{Rothhardt2013-th} and its damage threshold, which matter most in the deep ultraviolet and mid-infrared. The route to the ultraviolet also differs between the two processes. In a $\chi^{(2)}$ amplifier one pump photon splits into two, so that signal and idler both lie at frequencies below the pump, and the ultraviolet is reached by a conversion stage after the amplifier \cite{Bruder2021-jo} or by an ultraviolet pump, where crystals are limited by two-photon absorption \cite{Tzankov2003-uv, Bradler2014-uv}. Degenerate four-wave mixing removes this asymmetry: two pump photons convert to a signal--idler pair at $\omega_i = 2\omega_p - \omega_s$, so a red-detuned signal places the idler \emph{above} the pump frequency, in the ultraviolet for a visible pump, provided the medium is transparent there.

Gas-filled hollow-core fibres offer a qualitatively different solution. Guiding light predominantly through gas rather than glass reduces material absorption and damage constraints, enables broadband transmission from the vacuum ultraviolet to the mid-infrared, and allows dispersion and nonlinearity to be continuously tuned via gas species and pressure \cite{Russell2014}. Because gas is intrinsically weakly nonlinear and capillaries are lossy waveguides \cite{Marcatili1964-md}, early demonstrations in gas-filled capillaries required high peak power, limiting practical amplification despite pioneering results in FWM-based frequency conversion \cite{Durfee1997-zv, faccio_optical_2009, kida_optical_2014}. Anti-resonant hollow-core fibres (AR-HCFs) overcome this limitation. Their dispersion and propagation loss are both low over a broad band \cite{Pryamikov2011-rn, Poletti2014-gt, Belardi2014-ci, Debord2019-st, Osorio2023-es, Petrovich2025-ak}, which allows efficient nonlinear interactions at low peak power, i.e. with microjoule-level amplifiers, and they have enabled an expanding range of processes from deep-ultraviolet \cite{Joly2011} and vacuum-ultraviolet \cite{Belli:15} generation to more recent cascaded harmonic generation reaching 69 nm \cite{Couch2020-vg}. %
Four-wave mixing in gas-filled fibres has so far produced fixed or narrowly tunable wavelength pairs: seeded conversion of a 400\,nm pump and 800\,nm seed to a 266\,nm idler at up to 38\% efficiency in kagom\'e fibre \cite{Belli2019}, deep-ultraviolet idlers in capillaries tuned through an external parametric amplifier \cite{Jailaubekov2005-uv}, continuum-seeded amplification in capillaries at gigawatt pump powers with gains of at most $\sim$20 dB \cite{kida_four-wave_2015, zurita-miranda_tunable_2022}, and band-edge-mediated mixing in anti-resonant fibres for down-conversion to the mid-infrared \cite{Gavara2020-be, Bai2024-mir}. High-gain amplification of a coherent broadband seed at microjoule pump energies and megahertz repetition rates, continuously tunable across the gain window by pressure and delay alone and with the idler in the ultraviolet, has not been demonstrated in any gas-filled fibre.

\begin{figure}[tbh]
\centering
\includegraphics[width=0.55\textwidth]{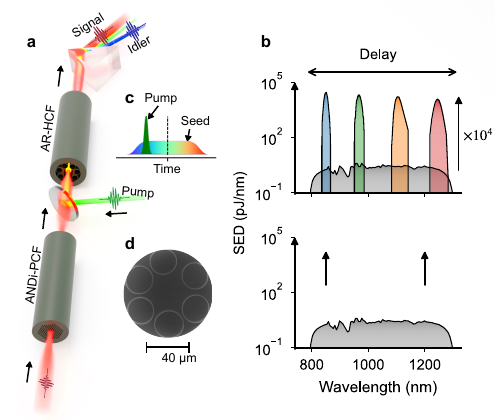}
\caption{\textbf{Working principle of the HOPA.} (a) Illustration of the experimental working principle. Ultralow-power-density supercontinuum generated in a photonic crystal fibre (PCF) is combined with a pump in a gas-filled anti-resonant fibre, amplifying the seed (red) and generating a UV idler (blue). (b) Microscopic image of the anti-resonant hollow-core fibre cross-section used in the experiment. (c) Concept illustrating our approach of selectively amplifying specific spectral bands rather than utilising a conventional supercontinuum, where power is typically spread broadly across the spectrum. This selective amplification significantly enhances spectral power density while reducing pump power requirements.
}\label{fig1}
\end{figure}

Tunable ultraviolet generation in gas-filled fibres is currently achieved via resonant dispersive-wave (RDW) emission, first demonstrated in anti-resonant fibres \cite{Joly2011} and now widely deployed in capillaries for practical deep-ultraviolet sources \cite{Travers2019-wv}. RDW excels where the shortest possible pulse is the goal, producing few-cycle pulses for attosecond science \cite{Krausz2009-oz, Nisoli2017-dk}. Many applications, however, need pulses matched to the measurement rather than minimised: in photoemission spectroscopy the time–energy resolution trade-off means an over-short probe sacrifices the spectral resolution required to resolve electronic structure \cite{Boschini2024-xz}, while transient absorption \cite{Maiuri2020-qv} and stimulated Raman imaging \cite{Prince2017-wb} demand bandwidths matched to the transitions and processes under study. Seeded parametric amplification serves this regime, delivering pulses whose duration and bandwidth are set independently by the pump and phase-matching conditions, and suppressing rather than amplifying seed noise \cite{Dobryakov2010-eb}.

Here, we demonstrate a gas-filled hollow-core optical parametric amplifier (HOPA) as a practical, reconfigurable platform for ultrabroadband amplification (Fig.~\ref{fig1}). Using a linearly chirped, coherent supercontinuum from an all-normal-dispersion photonic crystal fibre as the seed, which enables filter-free wavelength selection through the pump–seed delay, we achieve spectral gains of 46 dB and pump-to-output conversion efficiencies up to \SI{36}{\percent}, with root-mean-square (RMS) signal fluctuations below \SI{1}{\percent}. Pumping at 515 nm yields signal amplification from 700–1400 nm and ultraviolet (UV) idler generation continuously tunable from 307–430 nm, with sub-100 fs pulses emerging near transform-limited without external compression. A second configuration at 1030 nm extends the idler coverage to 2020 nm and delivers signal and idler pulses as short as 28 fs and 37 fs. Stable operation at repetition rates up to 1 MHz delivers average ultraviolet idler powers in the hundreds of milliwatts, measured in burst mode. That limit is set by the pump energy available at high repetition rate and by the second-harmonic layout, not by the fibre. These results establish gas-filled AR-HCFs as a reconfigurable OPA architecture with a natural pathway to the vacuum ultraviolet and mid-infrared.

\section{Results}

In our system, parametric amplification arises from FWM, in which an intense pump transfers energy to a coherent seed signal while generating an idler \cite{Stolen1982-ta, Hansryd2002-ft}. The key enabling property of gas-filled hollow-core fibres is that phase matching can always be satisfied: for any target signal frequency, there is a gas density $\rho=\rho_\mathrm{LPM}$ that compensates the linear phase mismatch, given by
\begin{equation}
  \rho_\mathrm{LPM} = \frac{u^2 c^2}{3\,A_g}\,
  \frac{1}{a^2\,\omega_p^4\left(1-\varepsilon^2\right)}
  \label{eq:density}
\end{equation}
\noindent where $\varepsilon = (\omega_s - \omega_p)/\omega_p$ is the normalised frequency detuning between signal and pump, $a$ is the fibre core radius, $u\simeq2.405$ is the fundamental-mode waveguide parameter, and $A_g$ is a gas-species-dependent constant (see Supplementary Section~\ref{app:D}). Equation~\eqref{eq:density} captures the platform in a nutshell: for any signal frequency within the guidance band there is a gas density that phase-matches it, so the amplified wavelength is set by pressure alone. Larger core diameters or higher pump frequency reduce the required density, thereby facilitating operation at lower pressures; lower pump frequencies or larger spectral separations have the opposite effect. This pressure-tunable phase matching is the mechanism that replaces crystal angle or temperature tuning in crystal-based OPA, with the advantage that it requires no mechanical or optical adjustment and can be performed continuously and rapidly. Moreover, within a given gas, fine pressure tuning can
continuously compensate for nonlinear phase mismatch (Supplementary Section~\ref{app:D1}; Refs.~\cite{Hansryd2002-ft, agrawal2000nonlinear}), re-optimise gain at each pump power level without any moving parts, favouring high-gain operation over an extended spectral range without the trade-off of a solid and fixed nonlinear material. The same expression specifies, in advance, the operating conditions of amplifiers in other spectral bands (Supplementary Section~\ref{app:D2}).

\subsection{Coherent supercontinuum seed}\label{Sec:seed_results}
\begin{figure}[tbh]
\centering
\includegraphics[width=0.5\textwidth]{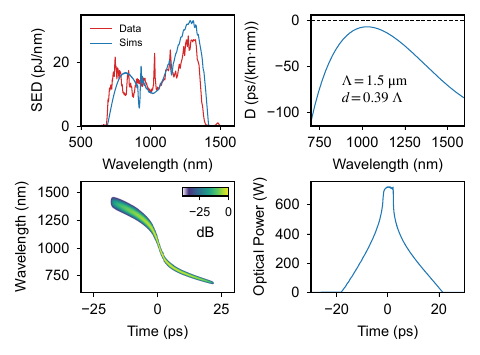}
\caption{\textbf{Coherent supercontinuum seed from the all-normal-dispersion fibre.} (a) Measured (red) and simulated (blue) spectral energy density of the supercontinuum seed. Simulations were performed using the fibre dispersion profile shown in (b), where the photonic crystal fibre (PCF) geometry is indicated by the pitch ($\Lambda=1.5~\mu$m) and hole diameter ($d=0.39\Lambda$). (c) Corresponding time-wavelength mapping (spectrogram) of the generated supercontinuum. (d) Temporal profile of the output supercontinuum pulse.}\label{fig2}
\end{figure}

A tunable amplifier requires both broadband gain and a broadband seed. Our seed is a coherent supercontinuum generated in an all-normal-dispersion photonic crystal fibre (ANDi-PCF) \cite{Heidt2017-xu, genier_ultra-flat_2021}, which provides an octave bandwidth and a near-linear chirp that maps wavelength onto arrival time. Overlapping this chirped seed with a shorter pump pulse inside the AR-HCF selects which spectral slice is amplified, so the output wavelength is set solely by the pump--seed delay, with no spectral filters or moving optics required. This is the tuning principle of optical parametric chirped-pulse amplification \cite{dubietis_trends_2006}, realised here without a separate stretcher and from a single broadband seed.

We generate the seed by coupling 400 fs, 1030 nm pulses into 1.9 m of commercial ANDi-PCF (with a mode-field diameter of 2.6 $\mu$m at 1064 nm). At 3.6 nJ of coupled input, the supercontinuum spans 800--1300 nm with a peak spectral energy density below 12 pJ/nm; raising the coupled input to 11 nJ extends it to 660--1400 nm. Both spectra agree closely with field-resolved simulations using the fibre's calculated dispersion (Fig.~\ref{fig2}a,b; Supplementary Section~\ref{sec:ANDiSims}). Because the dispersion of the ANDi fibre is everywhere normal, the supercontinuum is coherent and low-noise \cite{genier_amplitude_2019}, with a chirp that is stable from shot to shot. With our long pump pulse, wavelength maps onto time at about 50 nm/ps on average over 870--1250 nm (Fig.~\ref{fig2}c), so a sub-picosecond shift of the pump--seed delay moves the amplified band by tens of nanometres, with a stage travel of 3 $\mu$m corresponding to 1 nm. We confirmed the linear time-to-wavelength mapping directly from the delay-dependent spectral shifts recorded during amplification (Supplementary Fig.~\ref{fig10}), which independently validates the temporal model of the seed.

\subsection{515 nm pumped HOPA: near-infrared amplification and ultraviolet generation}\label{Sec:515HOPA_results}
\begin{figure}[tbh]
\centering
\includegraphics[width=0.99\textwidth]{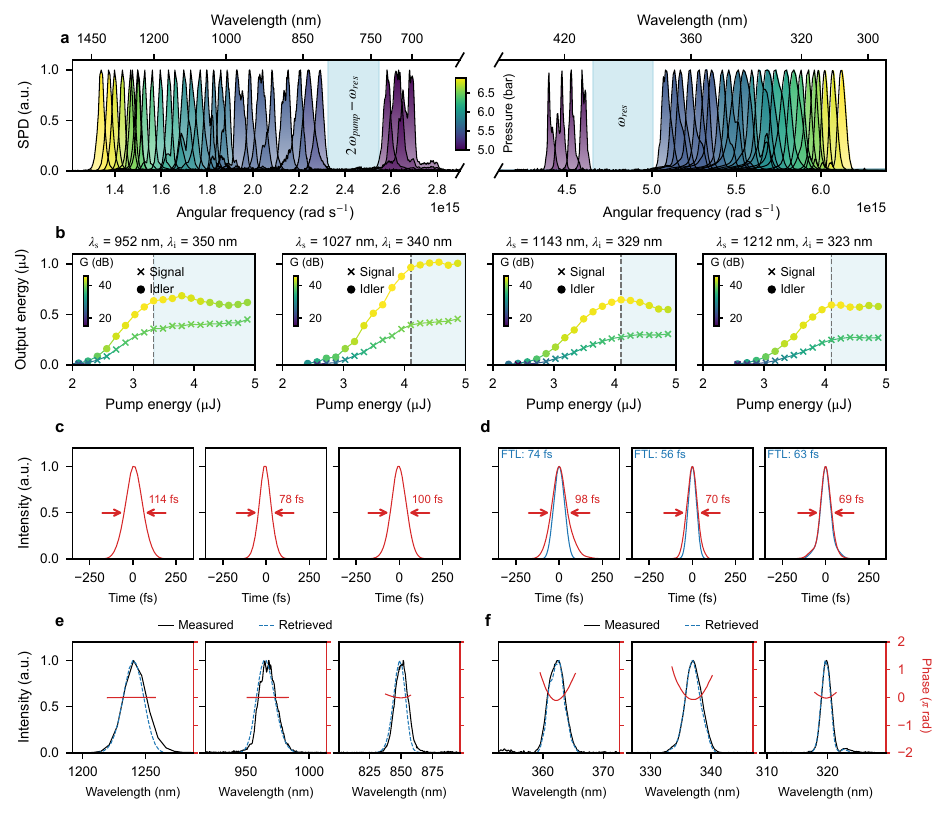}
\caption{\textbf{Broadband optical parametric amplification and ultraviolet generation in AR-HCF pumped at \SI{515}{\nano\meter}.} (a) Measured output spectra of the amplified near-infrared (NIR) seed and the simultaneously generated ultraviolet (UV) idler, illustrating the full tunability range achieved by optimising the argon pressure (\SIrange{5.0}{6.9}{\bar}) and pump pulse energy (\SIrange{2}{5}{\micro\joule}).  
(b) Output pulse energies of different signal–idler pairs as a function of pump energy. Maximum pulse energies of \(\sim\)\SI{1.0}{\micro\joule} (idler, x markers) and \(\sim\)\SI{0.4}{\micro\joule} (signal, o markers) were obtained, corresponding to total conversion efficiencies exceeding \SI{34}{\percent}. Spectral gain (indicated by the colour scale of the curves) reached up to \SI{46}{\decibel} for the idler and \SI{40}{\decibel} for the signal.  
(c,d) Temporal intensity profiles of representative amplified signal (c) and idler (d) pulses retrieved via second-harmonic generation (SHG) and difference-frequency generation (DFG) frequency-resolved optical gating (FROG), respectively. The amplified signal pulses exhibit durations from \SI{80}{\femto\second} to \SI{115}{\femto\second}, closely matching their transform-limited values, while the idler pulses range from \SI{70}{\femto\second} to \SI{100}{\femto\second}, with corresponding transform-limited durations between \SI{56}{\femto\second} and \SI{74}{\femto\second}.  
(e,f) Comparison of FROG-retrieved (dashed blue) and directly measured (black) fundamental spectra for the same signal (e) and idler (f) pulses. The retrieved phase (red) is shown on the secondary axis.}
\label{fig3}
\end{figure}

Parametric amplification was demonstrated in a 45\,cm length of commercial AR-HCF (32\,µm core diameter, a single ring of six silica capillaries, wall thickness of approximately 175 nm), filled with argon at pressures between 5.0 and 6.9\,bar. Pump pulses at 515\,nm (320\,fs, up to 5\,\textmu J) were combined with the chirped supercontinuum seed using a 600\,nm long-pass dichroic mirror and coupled into the fundamental mode of the fibre. A commercially available fibre was chosen deliberately, so that the system can be reproduced with off-the-shelf components and standard laboratory infrastructure. Full experimental details are given in Methods and Supplementary Section~A.

Figure~\ref{fig3}a shows the amplified output spectra as the pump--seed delay and argon pressure are optimised (see Supplementary Section~\ref{sec:supportdataFigures}). The system is continuously tunable across signal wavelengths from 700\,nm to 1400\,nm, with a simultaneously generated UV idler tunable from 307\,nm to 430\,nm, covering a combined signal-plus-idler span of about 1100\,nm from a single 45\,cm fibre. The larger frequency shifts required a higher argon pressure, in agreement with Eq.~\eqref{eq:density}, and amplification was obtained across the whole range apart from a gap in the idler between 375\,nm and 405\,nm. This gap is expected from the first cladding resonance of the fibre, centred at $\lambda_{res}=2t\sqrt{n^2-1}\simeq 380 \mathrm{~nm}$ \cite{Yu2016-vx, Vincetti2016-vl}, with core-wall thickness $t= 175\ \textrm{nm}$ and fused silica refractive index $n$, and it appears correspondingly in the amplified signal at $2\omega_p -\omega_{res}$, as shown by the shaded area in Fig.~\ref{fig3}a.

Spectral gains reached 46\,dB for the idler and 40\,dB for the signal across the tuning range (Fig.~\ref{fig3}b and Supplementary Fig.~\ref{fig9}). Gain figures throughout are spectral gains: the output spectral energy density in the signal or idler band referenced to the seed spectral energy density at the input (Supplementary Section~\ref{sec:gainestimation}). In absolute terms, spectral energy densities increased from a few picojoules per nanometre in the seed to tens or hundreds of nanojoules per nanometre at the output, an increase of more than four orders of magnitude. The maximum idler pulse energy of 1.0\,\textmu J was obtained at 340\,nm, alongside a 0.4\,\textmu J amplified signal at 1027\,nm, corresponding to a total conversion efficiency (signal+idler) of 34\% at 4.1\,\textmu J pump energy and 5.7\,bar. Across most of the tuning range, idler energies exceeded 0.6\,\textmu J and signal energies exceeded 0.22\,\textmu J, with total conversion efficiencies above 20\%.

The temporal quality of the amplified fields was measured (Fig.~\ref{fig3}c,d) and benchmarked against full-field numerical simulations (Supplementary Section~\ref{sec:temporal515}). The amplified signal pulses had durations between 80 fs and 115 fs, close to their transform-limited values, while the ultraviolet idler pulses had durations between 70 fs and 100 fs against transform limits of 56--74 fs. Both signal and idler therefore emerge at least 2.5 times shorter than the 515 nm pump pulse, without external dispersion compensation. Together with the measured conversion efficiencies, these durations correspond to signal and idler peak powers of a few megawatts, which is sufficient for further nonlinear compression stages \cite{Russell2014}. This is obtained from seed pulses with a peak power below 200 W and pump pulses with a peak power below 12.4 MW.

\subsection{1030 nm pumped HOPA: visible/near-infrared amplification and short-wave-infrared idler generation}
\label{Sec:1030HOPA_results}
\begin{figure}[tbh]
\centering
\includegraphics[width=\textwidth]{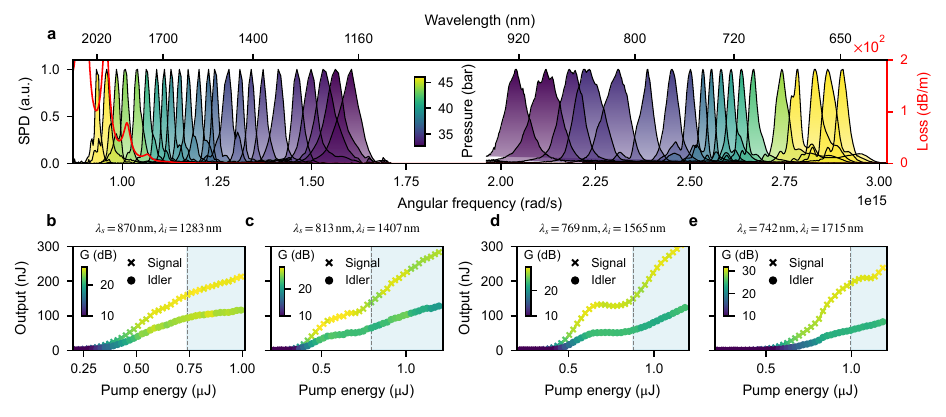}
\caption{\textbf{Near-infrared amplification and short-wave-infrared idler generation in the HOPA pumped at \SI{1030}{\nano\meter}.}  
\textbf{a,} Measured output spectra of the amplified near-infrared (NIR) signal and corresponding idler, showing full tunability achieved by varying pump–seed delay and gas pressure (\SIrange{32}{46}{\bar}). Wavelength tunability spanned \SIrange{649}{924}{\nano\meter} for the signal and \SIrange{1178}{2018}{\nano\meter} for the idler.  
\textbf{b}--\textbf{e,} Output pulse energies as a function of pump energy. Saturation was achieved below \SI{1}{\micro\joule}, with maximum conversion efficiency of \SI{36}{\percent}. Spectral gain reached up to \SI{32}{\decibel} for the signal and \SI{24}{\decibel} for the idler. The shaded region indicates the pump energies at which spectral overlap occurs among the pump, signal, and idler (see Supplementary Section~\ref{sec:EnergyMeasure1030}).  
}\label{fig4}
\end{figure}

To demonstrate the spectral versatility of the platform, we operated the HOPA with the fundamental 1030\,nm, 400\,fs output of the same Yb:YAG laser as pump. A second commercial single-ring AR-HCF of identical core diameter (32\,\textmu m) but thicker capillary walls (230\,nm) was used, which shifts the guidance window to 500--2000\,nm and accommodates the longer-wavelength idler. Seeding with the blue side of the supercontinuum seed (660--950\,nm) maximises the achievable frequency shift, since the detuning between 660\,nm and the 1030\,nm pump is approximately twice that available on the red side, and therefore gives the broadest idler coverage. Krypton at pressures between 32 and 46\,bar was used as the filling gas; its dispersion constant $A_g$ is about twice that of argon (Supplementary Section~\ref{app:D1}), which halves the density required for phase matching at this pump wavelength and brings the operating pressure into a practical range.

Figure~\ref{fig4}a shows the amplified output as the pump--seed delay and gas pressure are optimised (see Supplementary Section~\ref{sec:supportdataFigures}). The signal is continuously tunable from 650 to 925\,nm and the corresponding idler from 1180 to 2020\,nm, which extends the coverage into the short-wave infrared up to the guidance limit of the fibre. Total conversion efficiencies exceeded 25\% across the full tuning range, with a maximum of 36\% at a signal wavelength of 870\,nm at 750\,nJ of pump energy. 
Gain saturation was reached at pump energies as low as 540\,nJ, because krypton has a stronger nonlinear response at high pressure. The nonlinear refractive index $n_2$ of krypton at 38\,bar is about 19 times that of argon at 6\,bar, so the nonlinear coefficient is roughly ten times larger despite the lower pump frequency, consistent with the order-of-magnitude reduction in the required peak power. The peak spectral gain reached 32\,dB at 740\,nm and remained above 20\,dB across most of the tuning range.

\begin{figure}[!tbp]
\centering
\includegraphics[width=\textwidth]{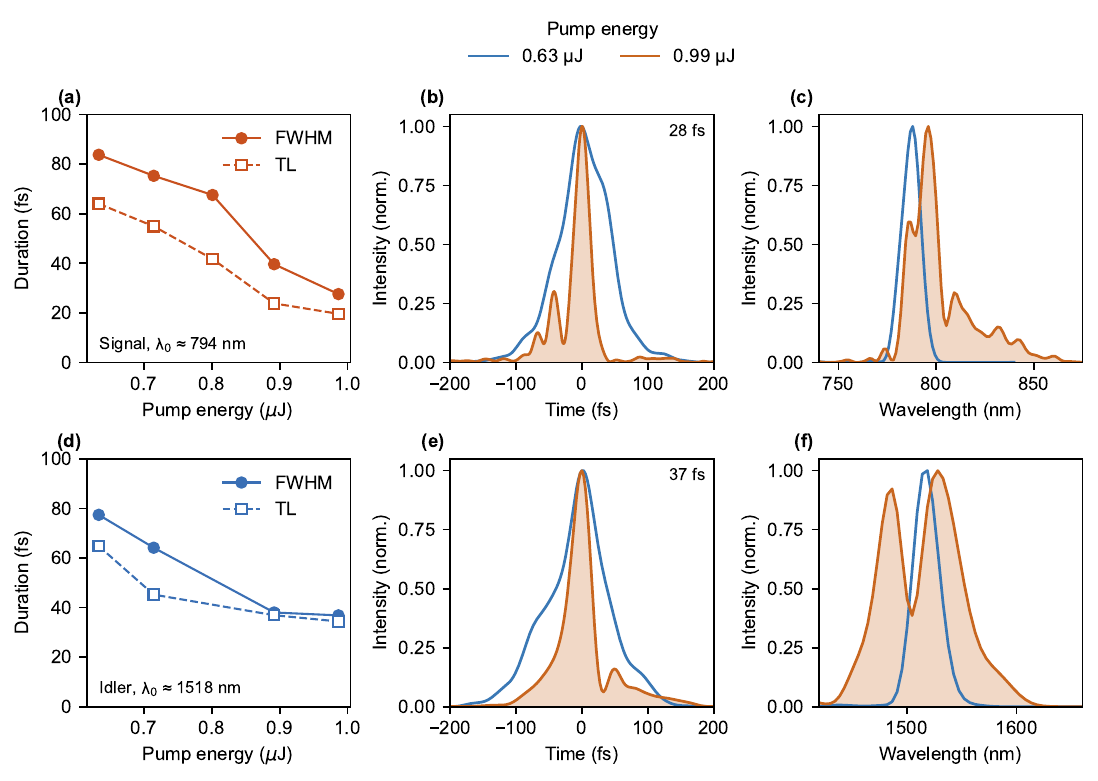}
\caption{\textbf{Directly compressed signal and idler pulses from the HOPA pumped at 1030\,nm.} \textbf{a,} Measured (filled symbols) and transform-limited (open symbols) pulse durations of the amplified signal as a function of pump energy in krypton at \SI{39.2}{\bar}, with the signal central wavelength spanning \SIrange{787}{802}{\nano\meter}.
\textbf{b,} Retrieved temporal profiles at pump energies of \SI{0.63}{\micro\joule} and \SI{1}{\micro\joule}, showing compression to \SI{27.6}{\femto\second}.
\textbf{c,} Corresponding signal spectra. \textbf{d--f,} Corresponding pulse characterisation of the generated idler (\SIrange{1511}{1522}{\nano\meter}), with pulse durations reaching \SI{36.8}{\femto\second} at \SI{1}{\micro\joule}. Measurements were performed at a repetition rate of \SI{100}{\kilo\hertz}. Pulse durations were retrieved using FROG without correcting for the dispersion introduced by \SI{7}{\milli\meter} of fused silica and \SI{2.3}{\meter} of air. Signal and idler pulses were characterised separately.
}\label{fig:compression}
\end{figure}

At the operating points of Fig.~\ref{fig4} the amplified pulses are mostly positively chirped (Supplementary Section~\ref{sec:temp1030}), consistent with normal-dispersion seeding, and the measured spectra support transform-limited durations between 36 and 83\,fs. 
The chirp, however, depends on the operating point: at fixed pressure and higher pump energy, both outputs shorten without a dispersive element (Fig.~\ref{fig:compression}).

While our work aimed to demonstrate spectral coverage, the same amplifier can be reconfigured so that both signal and idler are short. At 39.2 bar of krypton and 0.99\,\textmu J of pump energy, the signal at 802 nm had a duration of 27.6 fs against a transform limit of 19.6 fs, and the idler at 1511 nm a duration of 36.8 fs against a transform limit of 34.3 fs. These durations are those measured at the FROG, after 7 mm of fused silica and 2.3 m of air, with no dispersive element in the path. The compression followed the pump energy at fixed pressure: at 0.63\,\textmu J the same outputs had durations of 84 fs and 77 fs (Fig.~\ref{fig:compression}). Signal and idler were characterised in separate measurements (Supplementary Section~\ref{sec:compression}).

\subsection{Power scalability and stability at MHz repetition rates}
\begin{figure}[!tbp]
\centering
\includegraphics[width=\textwidth]{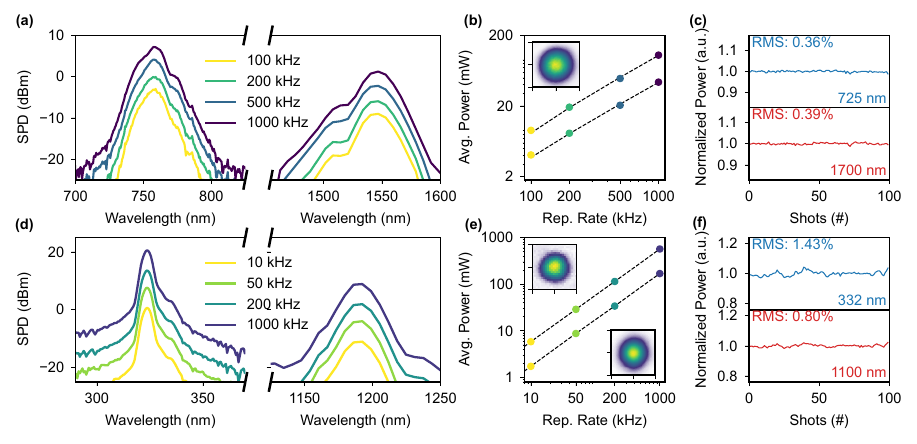}
\caption{\textbf{Power scalability and output stability.}
(a–c) \SI{1030}{\nano\meter}-pumped HOPA. (a) Output spectra of the near-infrared signal and idler at repetition rates from \SI{100}{\kilo\hertz} to \SI{1}{\mega\hertz} in continuous pulsed operation. (b) Average output power of signal and idler versus repetition rate (double-logarithmic scale); inset shows the signal beam profile. (c) Output power stability of the signal (blue) and idler (red), quantified by measuring the integrated spectral power of each over \SI{100}{\second} with one spectrum acquired per second; the root-mean-square (RMS) fluctuations are indicated, which is comparable to the pump (\SI{0.2}{\percent}).
(d–f) \SI{515}{\nano\meter}-pumped HOPA. (d) Output spectra of near-infrared signal and ultraviolet idler at effective repetition rates from \SI{10}{\kilo\hertz} to \SI{1}{\mega\hertz} in burst mode. (e) Average output power versus repetition rate, with insets showing the signal and idler beam profiles. (f) Integrated power stability over \SI{100}{\second} for signal (blue) and idler (red), with RMS fluctuations indicated.
}\label{fig5}
\end{figure}
Both HOPA configurations were scaled in repetition rate up to 1\,MHz, the limit of the available pump laser.

For the 1030\,nm-pumped HOPA, the repetition rate was increased continuously from 100\,kHz to 1\,MHz. Average output powers scaled linearly with repetition rate throughout (Fig.~\ref{fig5}b), reaching 105\,mW for the amplified signal and 44\,mW for the idler at 1\,MHz with 610\,mW of pump power. Spectral outputs remained identical across the full repetition-rate range (Fig.~\ref{fig5}a), confirming that no thermal- or plasma-related degradation occurs at these average power levels, in contrast to RDW-based systems \cite{Tani2025-ep}.

For the 515\,nm-pumped HOPA, repetition-rate scaling was performed in burst mode, because the pump energy available at high repetition rate and the second-harmonic layout did not allow continuous operation. Burst operation probes fast plasma-induced instabilities separately from slow thermal dynamics. Within these limits, we achieved burst envelopes of 50 pulses at effective repetition rates up to 1\,MHz. Average powers of 440\,mW for the UV idler and 160\,mW for the NIR signal were recorded during the burst, with spectral power densities of up to 100\,mW/nm for the idler. As in the 1030\,nm case, the output spectra remained stable across the full repetition-rate range (Fig.~\ref{fig5}d,e) with no sign of degradation or instabilities.

Output stability was quantified by recording spectra at 1-second intervals for 100 seconds under fixed operating conditions. For the 1030\,nm HOPA, RMS fluctuations were 0.36\% for the signal and 0.39\% for the idler, close to the pump laser fluctuations of 0.2\%, which indicates that the amplification adds little noise. For the 515\,nm HOPA, the amplified signal exhibited 0.8\% RMS fluctuations and the ultraviolet idler 1.43\% (Fig.~\ref{fig5}f). The signal value matches the pump noise level in burst mode and represents a more than tenfold reduction from the 10.7\% shot-to-shot noise of the unamplified seed at the same wavelength. This noise suppression follows from the saturated parametric gain and is relevant to noise-sensitive applications such as stimulated Raman spectroscopy and pump--probe measurements, where the HOPA acts as a noise filter on the seed. The fibres themselves show no ultraviolet-induced degradation over hundred-hour timescales \cite{Adamu2020-if}, and solarisation-free ultraviolet pulse delivery in anti-resonant fibre is established \cite{yu_single-mode_2018}.

\section{Discussion}

We have demonstrated that a gas-filled anti-resonant hollow-core fibre, seeded by a coherent all-normal-dispersion (ANDi) supercontinuum, operates as a high-gain, continuously reconfigurable optical parametric amplifier. The hybrid architecture decouples seed generation from parametric gain: the ANDi-PCF generates a coherent, chirped, broadband seed with low spectral energy density, while the gas-filled AR-HCF then provides tunable, high parametric gain, selected by pump-seed delay and phase-matched by pressure. This separation avoids the main weakness of a conventional supercontinuum source, since the energy is no longer spread across a broad spectrum and can instead be concentrated into a selected signal--idler pair.

The measured spectral gain substantially exceeds prior parametric amplification in gas-filled hollow fibres. Capillary-based four-wave-mixing OPAs have reached at most $\sim$20 dB, and only with pump peak powers above 1 GW \cite{kida_four-wave_2015,ciriolo_generation_2018, zurita-miranda_tunable_2022}, because in a capillary the nonlinear interaction can be strengthened only by reducing the core size, which sharply raises the propagation loss \cite{Marcatili1964-md}. Here, the HOPA reached 46 dB of gain at a pump peak power of 12 MW, driven by a microjoule-class Yb amplifier. Because the seed is amplified without soliton self-compression, the intensity in the core remains well below the ionisation threshold of the filling gas, and we observe linear power scaling with unchanged spectra up to 1 MHz. Soliton-based sources, by contrast, rely on self-compression, which drives the intensity high enough to ionise the gas \cite{Holzer2011-tq}, thereby constraining the repetition rate \cite{Tani2025-ep}. 

The 46 dB reported here is a spectral-power-density gain, measured in a single pass from a seed of a few picojoules per nanometre, and is not directly comparable to the 41 dB power gain of the dispersion-engineered multipass bulk-crystal amplifier of Ref. \cite{Nagele2025-ai}, obtained from a microwatt-level seed across 12 THz. The two operate in different regimes, and what distinguishes the present work is its continuous spectral reconfigurability more than the value of the gain. This reconfigurability separates the source from both bulk-crystal and earlier fibre amplifiers. In multipass crystal amplifiers, the accessible band is constrained by the crystal and by intracavity coatings that must simultaneously provide dispersion compensation, idler suppression and broadband reflection over a single design window; extension to the deep ultraviolet or mid-infrared requires new coatings that become increasingly difficult to realise at those wavelengths \cite{Nagele2025-ai}. In the present system, the only wavelength-selective element in the beam path is the dichroic combiner, and the amplified signal–idler pair and its bandwidth are set entirely by gas pressure and pump–seed delay. Both are continuous and require no realignment. The delay-based tuning proceeds at about 1 nm per 3 µm of stage travel and changes nothing else in the beam path, whereas in crystal systems angle or temperature tuning couples to beam pointing and delay, which must then be re-optimised.

Relative to RDW emission, a recent route to tunable ultraviolet in gas-filled fibres \cite{Joly2011, Travers2019-wv}, the HOPA is complementary. RDW produces sub-3 fs pulses \cite{Travers2019-wv} suited for attoscience \cite{Krausz2009-oz, Nisoli2017-dk}. In contrast, the HOPA produces pulses whose duration and bandwidth follow the pump and phase-matching conditions rather than being minimised: here, 70--100 fs in the ultraviolet, with near-infrared bandwidths that support sub-50 fs. However, the platform is not restricted to this regime. The 1030 nm HOPA already delivers signal pulses of 28 fs at higher pump energy (Fig.~\ref{fig:compression}), and shorter pump pulses, shorter fibres or a post-compression scheme such as soliton self-compression \cite{Russell2014, Travers2019-wv} can be expected to shorten the output further. The two regimes also differ in their noise. Saturated parametric gain clamps the output fluctuation to that of the pump \cite{Guilberteau2023-nw, Martin2024-lo}, which is why the amplified 515 nm signal is more than ten times quieter than the unamplified seed. Dispersive-wave generation, in contrast, transfers pump noise through its highly nonlinear dynamics, with pulse-to-pulse fluctuations of 33\% for a mid-infrared pump with 5.5\% noise \cite{Adamu2020-if} and 1.9\% for a pump with sub-1\% noise \cite{Smith2020-wv}.

The two routes can also be compared through the ratio of ultraviolet output peak power to pump peak power (Supplementary Section~\ref{sec:peakpower}, Table~\ref{tab:peakpower}). For the HOPA this ratio is 0.27 to 0.63 between 320 and 363 nm, taken as a lower bound, against 0.10 to 0.24 for dispersive-wave sources. It is reached at a pump peak power of about 12 MW, which is 30 to 1500 times lower and is taken directly from the laser, with no pulse compression before the fibre.

The output duration and bandwidth can be engineered through the pump, the seed chirp and the fibre length. The pump bandwidth and the seed chirp set the spectral slice that is amplified, while the fibre length trades gain bandwidth against peak power: longer fibres provide higher gain over a narrower band, and shorter fibres a broader band at higher peak power. The core radius independently sets the energy scale, since the phase-matched gas density scales as $a^{-2}$ in Eq.~\eqref{eq:density}, so that the same interaction is reproduced in a larger core at proportionally higher pulse energy. While scaling with repetition rate is demonstrated in this work, the energy headroom is bounded by the fluence at the core-wall interface, which permits millijoule-class operation in larger cores \cite{Lekosiotis2023-dl}. Quantitative energy scaling with core size will be reported separately.

The synchronised two-colour output, the tunable ultraviolet idler with femtosecond duration and the stable operation up to 1 MHz make the source appealing for time-resolved spectroscopy. At repetition rates of 100 kHz and above, the sensitivity of pump--probe spectroscopy is limited by the intensity noise of the source \cite{Schwarzl2022, Hall2023, Kearns2017}. In time- and angle-resolved photoemission (TR-ARPES), energy and temporal resolution are Fourier-coupled ($\Delta E(\textrm{eV})\,\Delta t(\textrm{fs})\simeq 1.82$) and must be balanced against each other \cite{Boschini2024-xz}. The 70--100 fs ultraviolet pulses measured here correspond to a transform-limited energy resolution of 18--26 meV. Pumped at the third harmonic of the Yb laser, the same platform is calculated to reach the deep ultraviolet (Supplementary Section~\ref{app:D2}). The low-noise signal and idler pairs, synchronised at the fibre output, suit transient absorption and pump-probe spectroscopy, with a span of about 1100 nm from a single fibre and the UV idler covering the excitation bands used in femtosecond studies of polycyclic aromatics \cite{Foggi1995}, halide perovskites \cite{Fu2017} and organic semiconductors \cite{Ogata2015}. Nucleobases and aromatic amino acids absorb below 300 nm and require the deep-ultraviolet extension of Supplementary Section~\ref{app:D2}. For femtosecond stimulated Raman spectroscopy, the source supplies the broadband probe with pump-limited stability \cite{McCamant2004, Prince2017-wb}, while the narrowband picosecond Raman pump is derived from the same laser by spectral filtering or compression \cite{McCamant2004, Pontecorvo2011}.
Several limitations remain, none of them fundamental to the platform. The first cladding resonance of the fibre in the 515 nm HOPA (Section~\ref{Sec:515HOPA_results}) produces a gap in the ultraviolet tuning range between 375 and 405 nm. Amplification was nevertheless demonstrated on both sides of the resonance, and the 1030 nm HOPA (Section~\ref{Sec:1030HOPA_results}) covers its full guidance band without interruption, so that the gap is a property of the specific fibre and not of the platform. The resonance gap can be displaced or moved entirely outside the operating band by adjusting the capillary wall thickness \cite{Vincetti2016-vl, Vincetti2019-oq}; wet-etching the cladding walls to 115 nm has recently been shown to eliminate the structural resonances between a near-infrared pump and the deep ultraviolet entirely \cite{Xiong2025-rf}. Fibre fabrication is advancing on the same front: anti-resonant fibres guiding from 190\,nm to 400\,nm have been drawn \cite{Mears2024-uv}, nested designs with ${\sim}100$\,nm membranes fabricated at kilometre yields \cite{Jasion2021-uvn}, and the fabrication routes to ultraviolet-guiding fibres recently reviewed \cite{Mears2026-persp}. At the operating points of Fig.~\ref{fig4} the 1030 nm output is positively chirped, as expected from seeding with the normal-dispersion side of the supercontinuum. At higher pump energy both outputs are short without external compression (Fig.~\ref{fig:compression}). MHz operation at 515 nm was performed in burst mode because of the limited laser energy and the design of the second-harmonic stage. Finally, the seed was injected using off-the-shelf optics with a coupling efficiency of 40\%, and achromatic coupling would provide uniform injection across the octave-spanning seed bandwidth and further increase the conversion efficiency.

Looking ahead, the spectral coverage can be extended in both directions (Supplementary Section~\ref{app:D2}). Pumping at the third or fourth harmonic of the Yb laser, 343 or 257 nm, would shift the idler into the deep and vacuum ultraviolet, while longer pump wavelengths (e.g., a Tm-based laser at \SI{2}{\micro\meter}) would extend it well into the mid-infrared. Cavity-enhanced operation of the same parametric process, demonstrated recently in a synchronously pumped hollow-core fibre optical parametric oscillator \cite{Almeghari2026-hopo}, offers a route to lower thresholds, reduced pulse energy, and higher repetition rates. A two-pump configuration of the same amplifier is reported separately (in preparation).

\section{Conclusions}

We have shown that a gas-filled anti-resonant hollow-core fibre, seeded by a coherent chirped supercontinuum, operates as an optical parametric amplifier tuned by gas pressure and pump--seed delay. Pumped at 515 nm, the HOPA reaches a spectral gain of 46 dB at a pump peak power of 12 MW and delivers an ultraviolet idler tunable from 307 to 430 nm, with pulses of 70 to 100 fs at the fibre output and no external compression. Pumped at 1030 nm, it extends the idler to 2020 nm with conversion efficiencies up to \SI{36}{\percent}, and it delivers signal and idler pulses as short as 28 and 37 fs. The output power scales linearly with repetition rate up to 1 MHz, with fluctuations close to those of the pump laser. The phase-matching density of Eq.~\eqref{eq:density}, confirmed by numerical modelling at both pump wavelengths (Supplementary Section~\ref{sec:temporal}), scales simply with core size and pump frequency. This scaling carries the design to other pump wavelengths: pumped at the third or fourth harmonic of the Yb laser, the HOPA is calculated to deliver its idler in the deep and vacuum ultraviolet (Supplementary Section~\ref{app:D2}), and anti-resonant fibres already guide with low loss in the ultraviolet \cite{Gao2018-uv, yu_single-mode_2018, Osorio2023-es, Mears2024-uv}. Together with parametric oscillation in the same fibre geometry \cite{Almeghari2026-hopo}, the amplifier demonstrated here provides the oscillator--amplifier pair on which crystal-based parametric technology was built, now in a medium that is chosen and tuned through the gas filling.

\backmatter
\section{Methods}

\textbf{Laser source.} All experiments used a commercial diode-pumped Yb:YAG chirped-pulse amplification laser delivering 400\,fs pulses at 1030\,nm with adjustable repetition rate from single shot to 1\,MHz. For the 515\,nm-pumped HOPA, second-harmonic generation in an LBO crystal provided pump pulses of 320\,fs duration with fundamental-to-SHG conversion efficiency up to 50\%. Pump pulse energy at the fibre input was controlled by a half-wave plate and thin-film polariser combination, with maximum available energies of 5\,\textmu J at 515\,nm and 1.5\,\textmu J at 1030\,nm.

\textbf{Supercontinuum seed generation.} Broadband seed pulses were generated by coupling a small fraction of the 1030\,nm fundamental (3.6\,nJ for the low-energy seed; 11\,nJ for the high-energy seed) into a 1.9\,m length of commercial all-normal-dispersion photonic crystal fibre (mode-field diameter 2.6\,\textmu m at 1064\,nm) using a 6.3\,mm focal length aspheric lens. The output was collimated with a 9.1\,mm aspheric lens. The all-normal dispersion profile imparts a near-linear positive chirp across the supercontinuum at about 50\,nm/ps on average over 870--1250\,nm, providing a monotonic time-to-wavelength mapping that enables filter-free spectral selection of the amplified band via pump--seed delay.

\textbf{Anti-resonant hollow-core fibre amplifier.} Both HOPA configurations used commercial single-ring AR-HCFs with a core diameter of 32\,\textmu m and a single ring of six silica capillaries. The 515\,nm-pumped HOPA used a 45\,cm fibre with \SI{175 \pm 10}{\nano\meter} capillary wall thickness, providing guidance from approximately 300\,nm to 1500\,nm; the 1030\,nm-pumped HOPA used a 55\,cm fibre with \SI{230 \pm 10}{\nano\meter} wall thickness, extending guidance to approximately 2000\,nm. Each fibre was mounted inside a sealed gas cell with uncoated fused-silica input and output windows. Argon (515\,nm configuration, 5.0--6.9\,bar) and krypton (1030\,nm configuration, 32--46\,bar) were used as filling gases, with pressure adjusted manually to optimise phase matching at each operating point. Seed and pump beams were combined using a 600\,nm long-pass dichroic filter (515\,nm case) or a 950\,nm short-pass dichroic (1030\,nm case) and co-coupled into the fundamental fibre mode. Pump coupling efficiency reached approximately 85\%; seed coupling reached up to 40\%, with alignment prioritised for pump coupling given the high gain.

\textbf{Output characterisation.} After the fibre, the output was collimated and spatially dispersed using a prism. For the 515\,nm configuration, the idler and pump spectra were measured with calibrated fibre-coupled spectrometers incorporating integrating spheres (Avantes); the amplified signal was characterised using a calibrated power meter (flat response to 2\,\textmu m) with spectral shape retrieved from two reflections off a wedge directed to additional fibre-coupled spectrometers. For the 1030\,nm configuration, two calibrated fibre-coupled spectrometers, each connected to a single integrating sphere, covered 200--1050\,nm and 1050--2500\,nm, respectively. All power measurements were back-propagated through the optical path to determine values at the fibre output facet. Repetition-rate scaling measurements were performed using calibrated, triggered spectrometers with exposure windows matched to the burst duration.

\textbf{Temporal characterisation.} Amplified signal pulses were characterised using a custom split-mirror SHG-FROG setup with a 10\,\textmu m BBO crystal. UV idler pulses were characterised using a DFG cross-correlation FROG (XFROG) setup with a synchronised 1030\,nm gate pulse and a 10\,\textmu m BBO crystal. Dispersion introduced by filters and optics in the beam path was estimated to contribute less than 400\,fs$^2$ of group-delay dispersion, which is negligible for the pulse durations of Figs.~\ref{fig3} and \ref{fig4}. For the shorter pulses of Fig.~\ref{fig:compression} the dispersion of the optics is given in Supplementary Section~\ref{sec:compression}. Full FROG traces and retrieval errors are provided in Supplementary Section~E.

\textbf{Numerical modelling.} Supercontinuum generation in the ANDi-PCF was modelled by numerically solving the generalised nonlinear Schr\"{o}dinger equation using the split-step Fourier method, with dispersion calculated from the fibre's structural parameters using empirical relations in \cite{Saitoh2005-sz}.
Pulse propagation in the AR-HCF was modelled numerically, with gas refractive indices and fibre dispersion
calculated using the Marcatili model for the capillary geometry. Full simulation parameters and validation against experimental data are given in Supplementary Sections~C and~E.3.

\section*{List of abbreviations}

ANDi: all-normal dispersion; AR-HCF: anti-resonant hollow-core fibre; DFG: difference-frequency generation; FROG: frequency-resolved optical gating; FWHM: full width at half maximum; FWM: four-wave mixing; HOPA: hollow-core optical parametric amplifier; NIR: near-infrared; OPA: optical parametric amplifier; PCF: photonic crystal fibre; RDW: resonant dispersive wave; RMS: root mean square; SHG: second-harmonic generation; TR-ARPES: time- and angle-resolved photoemission spectroscopy; UV: ultraviolet.

\section*{Declarations}

\textbf{Availability of data and materials.} The data that support the plots within this paper and other findings of this study are available from the corresponding author upon reasonable request. The code used in this study will be made available from the corresponding author upon reasonable request.

\noindent \textbf{Competing interests.} The authors declare no competing financial interests. A.~Ab.\ is employed by ASML Holding.

\noindent \textbf{Funding.} F.B. is supported by the Royal Academy of Engineering under the Research Fellowship grant No.\ RF/202021/20/310 and by the Royal Society (RGS/R1/221085), and acknowledges research funding from ASML.

\noindent \textbf{Authors' contributions.} F.B. conceived and led this work, proposed the initial theory and experimental design, and secured funding. A.~Al.\ and F.B. contributed to the experimental implementation and refinements, data acquisition and analysis, and drafted the manuscript. All authors contributed to the discussion of the results and the editing of the manuscript.

\noindent \textbf{Acknowledgements.} The authors would like to thank the LUPO group and Marcello Ferrera at Heriot-Watt University for helpful discussions.

\section*{Supplementary materials}
Supplementary materials are presented below.

\clearpage
\begin{appendices}

\section{Experimental setup and diagnosis}
\label{sec:experimental_setup}
\renewcommand{\thefigure}{A\arabic{figure}}
\setcounter{figure}{0}

\begin{figure}[tbh]
\centering
\includegraphics[width=0.95\textwidth]{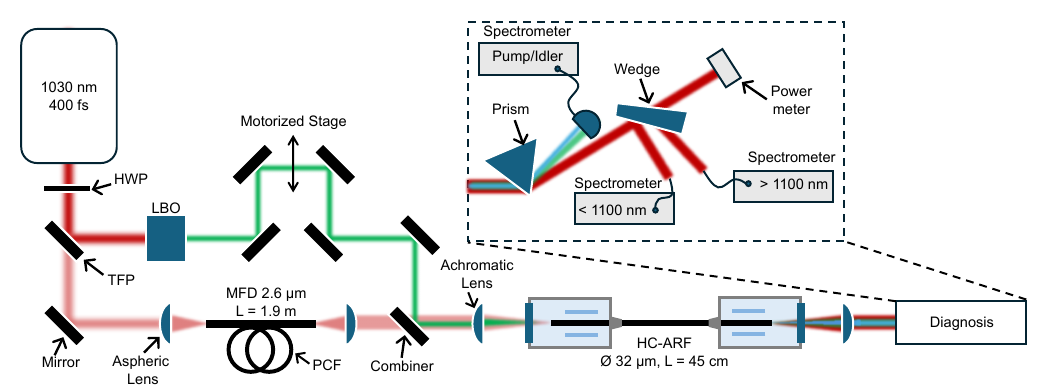}
\caption{\textbf{Experimental setup of the 515-nm Pumped HOPA.} The \SI{1030}{\nano\meter} laser output was split into two parts: a small portion was used to drive the supercontinuum generation in the ANDi-PCF, while the remaining energy was frequency-doubled to pump the HOPA. The optical delay between the pump and seed pulses was adjusted with a motorised linear stage. The two beams were combined and co-coupled into the gas-filled AR-HCF. At the fibre output, the pump, signal, and idler were spatially separated using a prism for spectral and power characterisation.}\label{fig6}
\end{figure}

\subsection{515-nm Pumped HOPA}

A schematic of the experimental setup is shown in Fig.~\ref{fig6}. The \SI{1030}{\nano\meter} laser output was divided into seed and pump arms. In the seed arm, the supercontinuum generated in the ANDi-PCF described in the Methods was collimated with a \SI{9.1}{\milli\meter} aspheric lens and subsequently expanded via a telescope formed by \SI{-50}{\milli\meter} and \SI{+100}{\milli\meter} focal length lenses. In the pump arm, the \SI{1030}{\nano\meter} pulses were frequency doubled to \SI{515}{\nano\meter} and used to pump the HOPA. A linear translation stage in this arm controlled the relative delay between the pump and chirped seed pulses. The two beams were combined using a \SI{600}{\nano\meter} long-pass dichroic filter, which reflected the \SI{515}{\nano\meter} pump and transmitted the seed. Both beams were co-coupled into the fundamental mode of the AR-HCF, with alignment optimised primarily for the pump coupling.

At the fibre output, the pump, signal, and idler were collimated and spatially separated using a prism. The idler and pump spectra were measured using calibrated fibre-coupled spectrometers with integrating spheres (Avantes). For the amplified seed, two reflections from a glass wedge were sent to fibre-coupled spectrometers without integrating spheres to retrieve spectral shape, while the transmitted beam was directed to a calibrated power meter. Measured powers were corrected for the transmission losses of the downstream optics to infer the corresponding values at the AR-HCF output facet.

\subsection{1030-nm Pumped HOPA}
The \SI{1030}{\nano\meter}-pumped HOPA retained the same overall experimental arrangement as the \SI{515}{\nano\meter}-pumped HOPA, with only the differences described here. The laser fundamental was used directly as the HOPA pump and was combined with supercontinuum seed using a \SI{950}{\nano\meter} short-pass dichroic filter, which transmitted the shorter-wavelength seed and reflected the pump.

For the output characterisation, the collimated fibre output was measured using a single integrating sphere connected to two fibre-coupled spectrometers, covering \SIrange{200}{1050}{\nano\meter} and \SIrange{1050}{2500}{\nano\meter}, respectively. The calibrated measurements provided both the spectral shape and absolute spectral power across the full HOPA output bandwidth.

\section{Pulse energy measurements and gain estimation}
\label{sec:gainestimation}
\renewcommand{\thefigure}{B\arabic{figure}}
\setcounter{figure}{0}

\begin{figure}[tbh]
\centering
\includegraphics[width=0.95\textwidth]{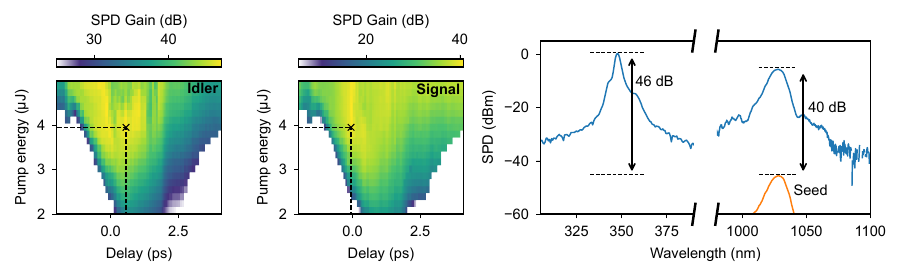}
\caption{\textbf{Spectral power density gain.} Spectral gain colour maps for the (left) idler and (middle) signal as a function of pump–seed delay and pump energy at \SI{5.7}{\bar}. Each point in the colour maps is obtained from a measured spectrum and represents the ratio of the maximum spectral power of the idler/signal to the input seed spectral power. The maximum gain is reached at the marked points, and the corresponding spectra are shown in the right panel, giving an idler with \SI{46}{\decibel} gain and a signal with \SI{40}{\decibel} gain. The seed spectrum is shown in orange for reference.}\label{fig8}
\end{figure}

\begin{figure}[tbh]
\centering
\includegraphics[width=0.95\textwidth]{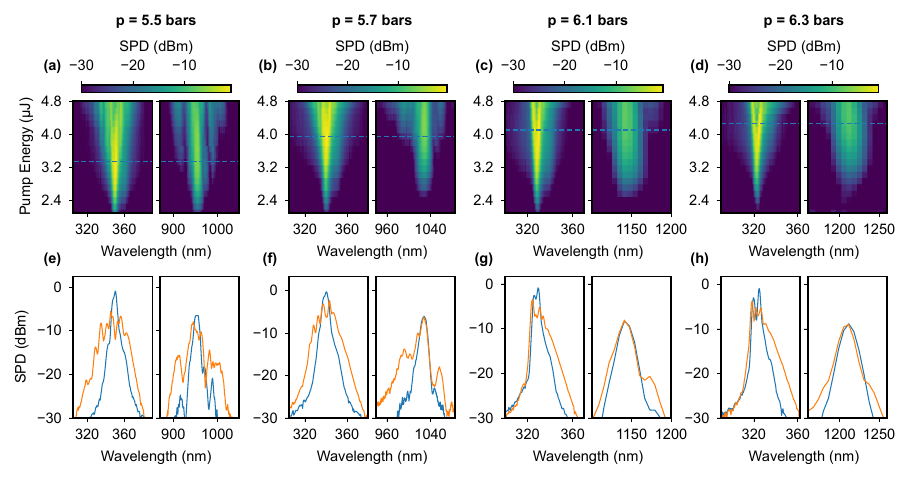}
\caption{\textbf{515 nm Pumped HOPA energy scans.} (a–d) Spectral evolution of the generated idler and amplified signal as the pump energy increases from \SI{2}{\micro\joule} to \SI{5}{\micro\joule}. The dashed blue line marks the pump energy at which the idler reaches maximum spectral power. (e–h) Corresponding spectra at the dashed line positions and at the maximum pump energy.}\label{fig9}
\end{figure}

\begin{figure}[tbh]
\centering
\includegraphics[width=0.95\textwidth]{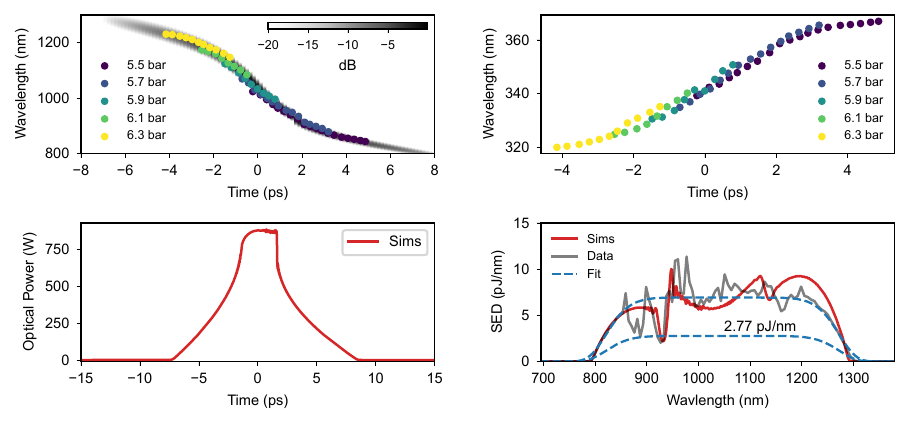}
\caption{\textbf{Time–wavelength mapping of the supercontinuum dynamics and comparison with simulation.}
Time–wavelength mapping of the amplified signal and generated idler, which was formed by recording the central wavelengths of the tunability spectra and their corresponding pump–signal delay positions. The central wavelengths of the idler and signal, calculated as the first moment of the spectral power density at each delay, are shown in the scatter plots as a function of pump–signal time delay (with zero delay mapped to the \SI{1030}{\nano\meter} part of the signal). The background heat map shows the simulated spectrogram of the system, which agrees well with the experimentally derived time–wavelength mapping.
}\label{fig10}
\end{figure}

\begin{figure}[tbh]
\centering
\includegraphics[width=0.95\textwidth]{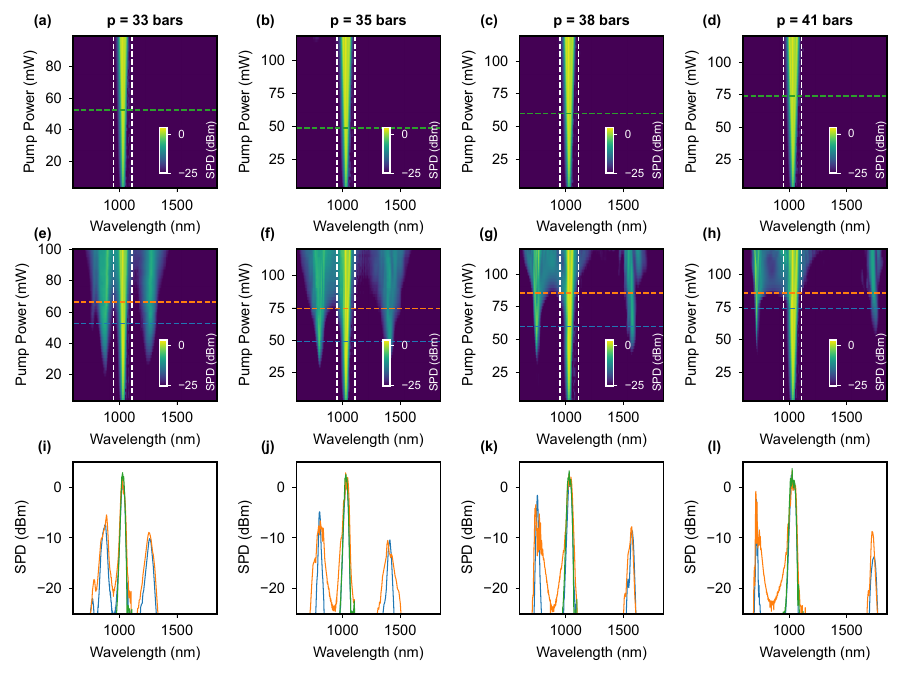}
\caption{\textbf{1030 nm Pumped HOPA energy scans.} (a–d) Spectral evolution of the pump alone (seed off) as the pump energy is increased. (e–h) Spectral evolution of the full output (pump, idler, and amplified signal) for pump energies up to \SI{1.5}{\micro\joule}. The dashed blue line marks the pump energy at which the idler reaches maximum spectral power. The dashed orange line indicates the onset of spectral overlap between pump, signal, and idler. (i–l) Spectra extracted at the dashed line positions in (a–h); the dashed green line corresponds to the same pump energy as the dashed blue line.}\label{fig11}
\end{figure}

\subsection{515-nm Pumped HOPA}
The amplified seed and generated idler spectra were recorded while adjusting the argon pressure from \SI{5.0}{\bar} to \SI{6.9}{\bar} and the pump pulse energy up to \SI{5}{\micro\joule}. This pressure range covered the full accessible signal--idler tuning range, including pairs for which the idler approaches the fibre resonance band. For the quantitative pulse-energy and gain measurements, pump-energy and pump--seed-delay scans were performed at pressures between \SI{5.5}{\bar} and \SI{6.5}{\bar}, in steps of \SI{200}{\milli\bar}. At each pressure, we scanned both the pump energy and the pump–seed delay. A calibrated output spectrum (of both the generated idler and the amplified signal) was recorded at every step. The pump energy was varied from \SI{2}{\micro\joule} to \SI{5}{\micro\joule}, while the delay was scanned over a \SI{7}{\pico\second} window. The position of the delay window was adjusted at each pressure so that the pump overlapped with the chirped seed spanning the HOPA gain bandwidth at that pressure.

To simplify the gain estimation, the measured seed spectrum was fitted with a super-Gaussian function. The fit was constrained so that its integrated energy matched the measured seed energy. This fit therefore provided a smoothed version of the supercontinuum. The amplitude of the fitted super-Gaussian was used as the reference input spectral power density (SPD). Spectral gain is defined as the ratio of the output SPD (pump on) to the reference SPD (pump off). The AR-HCF loss was negligible across the seed spectrum, so the measured seed energy at the output is a good approximation of the coupled energy. The seed coupling was estimated by comparing the input and output spectra. Coupling measurements were performed at two different $z$ positions of the ANDi output collimation lens to find the maximum coupling. The best coupling ratio achieved was \SI{40}{\percent}, which corresponds to \SI{2.77}{\pico\joule} coupled spectral energy. The maximum coupling was assumed over the full spectral band. In practice, the coupled energy was often lower than \SI{2.77}{\pico\joule}, so this gain estimate is conservative.

As an example, Fig.~\ref{fig8} shows two-dimensional colour maps of the spectral gain at \SI{5.7}{\bar}. The data are plotted as a function of pump pulse energy and pump–seed delay. The delay axis was referenced such that zero delay corresponds to the \SI{1030}{\nano\meter} spectral component of the seed. The gain factors and pulse energies in Fig.~\ref{fig3}b were extracted from these scans. The full spectral evolution of the energy scans is shown in Fig. \ref{fig9}. The dashed blue line (in a--d) marks the pump energy where the idler reached maximum spectral power. At higher pump energies, the idler energy increased, but the spectral power decreased, indicating the end of exponential gain and the onset of saturation.
A time--wavelength mapping of the ANDi supercontinuum was also obtained from the pump--delay scans. For this measurement, the pump–seed delay positions were recorded together with the signal/idler central wavelengths (calculated from the first spectral moment of the tunability spectra) at a fixed moderate pump energy. This pump energy was selected to keep the signals and idlers narrow. We defined the \SI{1030}{\nano\meter} wavelength as the zero-delay reference. The resulting experimental mapping (Figure \ref{fig10}) was then compared with the simulated spectrogram. The good agreement confirmed the simulated temporal profile of the supercontinuum generated in the  ANDi-PCF.

\subsection{1030 nm Pumped HOPA}
\label{sec:EnergyMeasure1030}
The higher-energy supercontinuum seed was used for the \SI{1030}{\nano\meter}-pumped HOPA. The spectral gain was estimated directly from the ratio of the amplified signal (generated idler) SPD to the coupled seed SPD measured with the pump blocked. Pump energy scans were performed at selected pump--seed delays spanning the tunability range. For each delay, we optimised both pressure and seed coupling before scanning the pump pulse energy. The corresponding spectral evolution is shown in Fig.~\ref{fig11}(a-h).
Because the pump, signal, and idler are spectrally close, particularly at lower pressures, wavelength integration limits were defined to separate their contributions. These limits were determined using pump-only scans and were chosen to be as close as possible to the pump spectral tails while still containing the full pump spectrum at the maximum pump energy, where the pump bandwidth was largest. These integration limits are indicated by the white dashed vertical lines in Fig.~\ref{fig11}(a--h).

The dashed orange lines indicate the pump energy at which the spectral intensity at the short-wavelength limit (\SI{950}{\nano\meter}) exceeds \SI{5}{\percent} of the signal peak. The dashed blue line indicates the pump energy corresponding to the first gain maximum. At higher pump energies, the signal and idler pulse energies generally continued to increase, while the peak SPD (gain) and corresponding gain decreased or exhibited non-monotonic behaviour. The corresponding spectra at these reference pump energies are shown in Fig.~\ref{fig11} (i--l), including the pump-only spectra at the first gain maximum.

\subsection{Supporting data for Fig.~\ref{fig3} and Fig.~\ref{fig4}}
\label{sec:supportdataFigures}
The following tables list the operating parameters of the measurements in Figs.~\ref{fig3} and \ref{fig4}.

\begin{table}[htbp]
\centering
\caption{Supplementary data for the tunability measurements of the \SI{515}{\nano\metre}-pumped HOPA (Fig.~\ref{fig3}). The table lists the generated central wavelength, the corresponding pump power, the measured signal/idler output power, and the gas pressure. The central wavelengths were calculated from the first moment of the spectral region above half maximum. Dashes indicate measurements taken close to the fibre anti-resonance, where spectra were recorded to show the accessible spectral coverage rather than to optimise or measure the maximum output power. The measurements were taken at a repetition rate of 10 kHz.}
\label{tab:hopa_515_wavelengths}

\small
\setlength{\tabcolsep}{4pt}
\renewcommand{\arraystretch}{1.05}

\begin{tabular}{rrrr|rrrr}
\hline

$\lambda$ (nm) &
Pump (\si{\micro\joule}) &
Output (\si{\micro\joule}) &
$P$ (bar) &

$\lambda$ (nm) &
Pump (\si{\micro\joule}) &
Output (\si{\micro\joule}) &
$P$ (bar) \\

\hline
308 & -- & -- & 6.9 & 718 & -- & -- & 5.0 \\
310 & -- & -- & 6.8 & 729 & -- & -- & 5.0 \\
313 & -- & -- & 6.8 & 823 & -- & -- & 5.4 \\
315 & -- & -- & 6.6 & 841 & -- & -- & 5.4 \\
316 & 4.87 & 0.234 & 6.5 & 856 & 4.10 & 0.403 & 5.5 \\
318 & 3.95 & 0.206 & 6.5 & 878 & 4.10 & 0.448 & 5.5 \\
320 & 3.95 & 0.232 & 6.3 & 905 & 3.79 & 0.419 & 5.5 \\
322 & 3.95 & 0.470 & 6.3 & 925 & 3.33 & 0.382 & 5.5 \\
326 & 4.26 & 0.472 & 6.1 & 948 & 3.49 & 0.375 & 5.5 \\
329 & 3.79 & 0.586 & 6.1 & 973 & 4.72 & 0.394 & 5.5 \\
332 & 4.26 & 0.638 & 5.9 & 998 & 4.10 & 0.284 & 5.7 \\
334 & 3.79 & 0.641 & 5.9 & 1012 & 3.79 & 0.358 & 5.7 \\
337 & 3.95 & 0.546 & 5.9 & 1029 & 3.64 & 0.215 & 5.7 \\
340 & 3.79 & 0.681 & 5.7 & 1052 & 4.26 & 0.307 & 5.7 \\
343 & 3.33 & 0.497 & 5.7 & 1064 & 4.87 & 0.272 & 5.9 \\
345 & 3.64 & 0.574 & 5.7 & 1087 & 4.87 & 0.330 & 5.9 \\
348 & 3.64 & 0.512 & 5.7 & 1108 & 4.87 & 0.275 & 5.9 \\
352 & 3.03 & 0.490 & 5.5 & 1132 & 4.87 & 0.282 & 6.1 \\
355 & 3.03 & 0.423 & 5.5 & 1153 & 4.26 & 0.224 & 6.1 \\
357 & 3.18 & 0.393 & 5.5 & 1179 & 4.87 & 0.152 & 6.1 \\
360 & 3.79 & 0.443 & 5.5 & 1206 & 4.87 & 0.253 & 6.3 \\
364 & 3.79 & 0.222 & 5.5 & 1232 & 4.87 & 0.228 & 6.3 \\
366 & 4.26 & 0.156 & 5.5 & 1254 & 4.87 & 0.087 & 6.5 \\
371 & -- & -- & 5.5 & 1276 & 4.87 & 0.027 & 6.5 \\
410 & -- & -- & 5.0 & 1285 & -- & -- & 6.6 \\
416 & -- & -- & 5.0 & 1315 & -- & -- & 6.7 \\
422 & -- & -- & 5.0 & 1345 & -- & -- & 6.8 \\
429 & -- & -- & 5.0 & 1370 & -- & -- & 6.9 \\
705 & -- & -- & 5.0 & 1405 & -- & -- & 6.9 \\
\hline
\end{tabular}

\end{table}

\clearpage

\begin{table}[htbp]
\centering
\caption{Supplementary data for the tunability measurements of the \SI{1030}{\nano\metre}-pumped HOPA (Fig.~\ref{fig4}). The measurements were taken at a repetition rate of 100 kHz.}
\label{tab:hopa_1030_wavelengths}

\small
\setlength{\tabcolsep}{4pt}
\renewcommand{\arraystretch}{1.05}

\begin{tabular}{rrrr|rrrr}
\hline

$\lambda$ (nm) &
Pump (\si{\milli\watt}) &
Output (\si{\milli\watt}) &
$P$ (bar) &

$\lambda$ (nm) &
Pump (\si{\milli\watt}) &
Output (\si{\milli\watt}) &
$P$ (bar) \\

\hline
649 & 175 & 0.628 & 46.0 & 1259 & 67 & 4.892 & 33.5 \\
657 & 155 & 1.210 & 46.0 & 1287 & 67 & 4.592 & 34.3 \\
665 & 145 & 3.377 & 46.0 & 1333 & 67 & 5.634 & 34.7 \\
678 & 170 & 20.615 & 46.0 & 1375 & 67 & 6.823 & 34.7 \\
687 & 155 & 18.256 & 44.0 & 1405 & 67 & 5.540 & 35.0 \\
706 & 100 & 15.511 & 42.0 & 1437 & 67 & 5.322 & 35.5 \\
714 & 100 & 24.581 & 41.0 & 1475 & 77 & 5.498 & 35.5 \\
722 & 90 & 22.211 & 40.0 & 1512 & 77 & 5.009 & 36.4 \\
730 & 90 & 22.344 & 39.2 & 1534 & 77 & 4.688 & 37.0 \\
737 & 90 & 15.150 & 38.0 & 1568 & 90 & 5.449 & 37.3 \\
743 & 90 & 15.094 & 37.3 & 1602 & 90 & 5.460 & 38.0 \\
753 & 90 & 13.299 & 35.5 & 1637 & 90 & 5.220 & 38.8 \\
768 & 83 & 4.604 & 35.0 & 1667 & 90 & 5.457 & 39.0 \\
789 & 52 & 3.231 & 35.0 & 1695 & 90 & 4.897 & 40.0 \\
817 & 52 & 3.120 & 34.5 & 1727 & 90 & 4.530 & 40.2 \\
844 & 52 & 2.414 & 34.5 & 1769 & 100 & 5.864 & 41.2 \\
862 & 52 & 1.949 & 33.7 & 1812 & 115 & 2.570 & 43.5 \\
889 & 52 & 2.875 & 32.7 & 1869 & 155 & 2.325 & 43.5 \\
924 & 52 & 1.246 & 32.7 & 1913 & 155 & 2.912 & 44.0 \\
1179 & 90 & 5.859 & 32.0 & 1965 & 163 & 0.863 & 46.0 \\
1208 & 90 & 8.252 & 32.0 & 2018 & 170 & 0.548 & 46.0 \\
1226 & 67 & 3.532 & 33.5 &  & & & \\
\hline
\end{tabular}

\end{table}

\section{Supercontinuum generation in ANDi PCF}
\label{sec:ANDiSC}
\subsection{Spectral measurements and processing}
\begin{equation} T(\lambda) \;=\; 1 - \exp\!\left( - \frac{a^2}{ 2 \, w(\lambda)^2 } \right)\end{equation} 
Where $T(\lambda)$ is the transmission fraction through the collimation lens at wavelength $\lambda$, $a$ is the lens aperture radius, $w(\lambda) = L_{\mathrm{lens}} \, \tan\!\left( \lambda/d_{\mathrm{mode}} \right)$ is the beam radius at the lens, $d_{\mathrm{mode}}$ is the fibre mode diameter, and $L_{\mathrm{lens}}$ is the distance from the fibre to the lens. The processed spectrum, after applying all calibration and clipping corrections, was used as the experimental reference for matching the simulations.

\subsection{Modelling of Pulse Propagation in the ANDi Fibre}
\label{sec:ANDiSims}
\renewcommand{\thefigure}{C\arabic{figure}}
\setcounter{figure}{0}

\begin{figure}[tbh]
\centering
\includegraphics[width=0.95\textwidth]{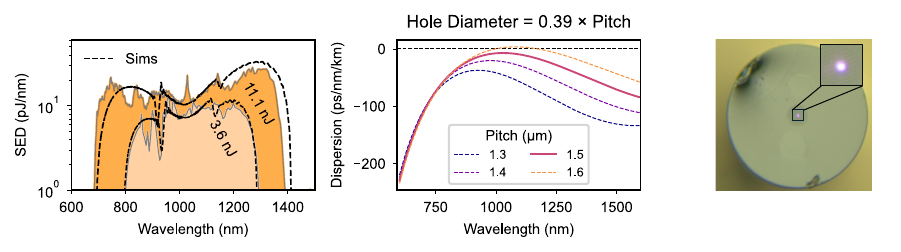}
\caption{Measured and simulated output spectra of the ANDi PCF (left) for two cases: a low-energy input used for most 515-nm-pumped HOPA measurements, and a high-energy input used for all 1030-nm-pumped HOPA measurements. The measured output energies are \SI{3.6}{\nano\joule} (simulated: \SI{3.7}{\nano\joule}) and \SI{11.1}{\nano\joule} (simulated: \SI{12.2}{\nano\joule}). Middle: analytically calculated dispersion profiles for different pitch sizes, with the solid line indicating the dispersion used in the simulations. Right: 10× microscopic image of the output facet of the ANDi fibre, showing the transmitted mode profile.}\label{fig12}
\end{figure}

\begin{figure}[tbh]
\centering
\includegraphics[width=0.95\textwidth]{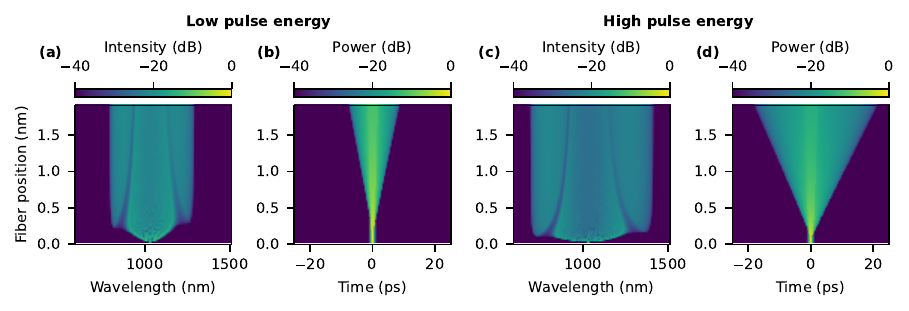}
\caption{\textbf{Simulation of supercontinuum generation in an ANDi PCF.} (a,b) Simulated spectral (a) and temporal (b) evolution of supercontinuum generation in the ANDi PCF pumped with a \SI{400}{\femto\second}, \SI{8.14}{\kilo\watt} pulse at \SI{1030}{\nano\meter}. (c,d) Corresponding spectral (c) and temporal (d) evolution for a higher peak power of \SI{26.84}{\kilo\watt}.}\label{fig13}
\end{figure}

Pulse propagation in the ANDi-PCF was simulated by numerically solving the generalised nonlinear Schrödinger equation (GNLSE) using the split-step Fourier method. The fibre dispersion was modelled from its photonic crystal fibre structure by systematically scanning the structural parameters—namely, the pitch ($\Lambda$) and hole diameter ($d$) — around their nominal values. The wavelength-dependent dispersion was calculated using the empirical relations described in \cite{Saitoh2005-sz}, and the resulting dispersion curves were fitted using a high-order polynomial to obtain the dispersion coefficients up to the desired order of accuracy. These coefficients, together with the calculated effective nonlinear coefficient $\gamma$, were used as inputs to the simulations.

The simulations were benchmarked against two experimental measurements: (i) the output spectrum and (ii) the time–wavelength mapping obtained from the pump--seed delay measurements. The parameter set providing the best agreement with both observables was $\Lambda = 1.5~\mu\mathrm{m}$ and $d = 0.39\,\Lambda$. While other parameter combinations reproduced spectra similar to the measured spectrum, they did not reproduce the experimentally observed time–wavelength mapping. Agreement with both the spectral and time–wavelength measurements therefore provides additional confidence in the simulated temporal structure of the supercontinuum pulse.

Figure \ref{fig10} shows the agreement between the simulation and the experiment for the low-energy case, along with the corresponding experimental time–wavelength mapping. Using the same structural parameters, we also simulated higher input pulse energies to reproduce the broader supercontinuum spectrum shown in Fig.~\ref{fig2}. Modelling this regime is more challenging, because the larger frequency shifts require accounting for additional effects such as wavelength-dependent loss. Nevertheless, the simplified model provides good agreement with the measured spectrum at high energy, as shown in Fig.~\ref{fig12} (left). The calculated dispersion curves in Fig.~\ref{fig12} (middle) show the effect of small variations in the fibre pitch around its nominal value, illustrating the sensitivity of the dispersion to uncertainties in fibre structure. Figure~\ref{fig13} shows the simulated spectral and temporal evolution along the ANDi-PCF for both the low- and high-energy input pulses.

\section{AR-HCF characteristics and amplification in gas}\label{app:D}
\renewcommand{\thefigure}{D\arabic{figure}}
\setcounter{figure}{0}

\subsection{Derivation of the phase-matching gas density}\label{app:D1}

Here we derive the phase-matching density $\rho_{\mathrm{LPM}}$ of Eq.~(1) of the main text for degenerate four-wave mixing (FWM) in a gas-filled hollow-core waveguide, assuming that pump, signal and idler all propagate in the fundamental mode. The propagation constant of a gas-filled hollow waveguide is well approximated by the Marcatili model~\cite{Marcatili1964-md},
\begin{equation}
  \beta(\omega) \simeq \frac{\omega}{c}\left[1 +
  \frac{\rho\,\delta(\omega)}{2} - \frac{u^2 c^2}{2 a^2
  \omega^2}\right],
  \label{eq:beta}
\end{equation}
where $a$ is the core radius, $u \simeq 2.405$ is the first zero of the Bessel function $J_0$ for the fundamental mode, and $\rho(p,T) = p\,T_0/(p_0 T)$ is the gas density relative to standard
conditions ($p_0$, $T_0$), at which the Sellmeier expansion $\delta(\omega)$ of the gas is specified. Far from electronic resonances ($\lambda^2 \gg C_j$), the two-term Sellmeier form of
Ref.~\cite{Borzsonyi2008-tx}, $\delta(\lambda) = \sum_j B_j \lambda^2/(\lambda^2 - C_j)$, is captured by its leading quadratic order,
\begin{equation}
  \delta(\omega) \simeq \delta_0 + A_g\,\omega^2,
  \qquad
  A_g = \frac{\sum_j B_j C_j}{(2\pi c)^{2}},
  \label{eq:sellmeier}
\end{equation}
with $\delta_0 = \sum_j B_j$ a constant and $A_g>0$ a gas-species-specific constant for normally dispersive gases far from absorption resonances (from \cite{Borzsonyi2008-tx} we obtain $A_g = 4.10\times10^{-38}$, $8.18\times10^{-38}$, $7.95\times10^{-37}$ and $1.61\times10^{-36}\,\mathrm{s^2}$ for He, Ne, Ar and Kr, respectively).

In degenerate FWM, energy conservation reads $2\omega_p = \omega_s + \omega_i$, so signal and idler are placed symmetrically about the pump: $\omega_{s,i} = \omega_p \mp \Delta$,
with $\Delta = |\varepsilon|\,\omega_p$ and $\varepsilon = (\omega_s - \omega_p)/\omega_p$ the normalised detuning of the main text. The linear phase mismatch, $\Delta\beta = \beta_s + \beta_i - 2\beta_p$, splits into a gas and a waveguide contribution, $\Delta\beta = \Delta\beta_g + \Delta\beta_w$; the vacuum terms $\omega/c$ cancel exactly by energy conservation.

Substituting Eq.~(\ref{eq:sellmeier}) into the gas part of Eq.~(\ref{eq:beta}), the constant $\delta_0$ also cancels and only the $A_g\,\omega^3$ terms survive:
\begin{equation}
  \Delta\beta_g = \frac{\rho A_g}{2c}
  \left[(\omega_p-\Delta)^3 + (\omega_p+\Delta)^3 - 2\omega_p^3\right]
  = \frac{3\rho A_g\,\omega_p \Delta^2}{c} \;>\; 0 .
  \label{eq:dbg}
\end{equation}
The gas contribution is therefore always positive (anomalous quadratic scaling with detuning) and grows linearly with density. The waveguide contribution is
\begin{equation}
  \Delta\beta_w = -\frac{u^2 c}{2 a^2}
  \left[\frac{1}{\omega_s} + \frac{1}{\omega_i} -
  \frac{2}{\omega_p}\right]
  = -\frac{u^2 c}{a^2}\,
  \frac{\Delta^2}{\omega_p\left(\omega_p^2 - \Delta^2\right)} \;<\; 0 ,
  \label{eq:dbw}
\end{equation}
which is always negative, independent of pressure, and diverges as the detuning approaches the pump frequency. Because the two contributions have opposite signs for any $(\omega_p, \Delta)$, a density can always be found at which they cancel: setting $\Delta\beta_g + \Delta\beta_w = 0$ yields
\begin{equation}
  \rho_{\mathrm{LPM}} =
  \frac{u^2 c^2}{3 a^2 A_g}\,
  \frac{1}{\omega_p^2\left(\omega_p^2 - \Delta^2\right)}
  =
  \frac{u^2 c^2}{3 A_g}\,
  \frac{1}{a^2\omega_p^4}\,
  \frac{1}{1-\varepsilon^2}
  \simeq
  \frac{2 c^2}{ A_g}\,
  \frac{1+\varepsilon^2}{a^2\omega_p^4}\,
  \label{eq:rholpm}
\end{equation}

Equation~\eqref{eq:rholpm} makes the scaling of the platform explicit: the phase-matching density decreases with the square of the core radius and with the fourth power of the pump frequency, while larger detunings (through the factor $1-\varepsilon^2$) and lighter, less dispersive gases require higher densities.

At high parametric gain and peak powers, the pump-driven Kerr nonlinear phase can no longer be neglected. In the continuous-wave, small-signal limit, maximum gain occurs when the linear mismatch compensates the nonlinear one~\cite{Cappellini1991-kw, agrawal2000nonlinear},
\begin{equation}
  \Delta\beta + 2\gamma P_p = 0,
  \label{eq:nl}
\end{equation}
with $\gamma$ the nonlinear coefficient and $P_p$ the pump peak power. Since $\Delta\beta$ varies linearly with density through Eq.~\ref{eq:rholpm}, this condition is satisfied by a small reduction in pressure below $\rho_{\mathrm{LPM}}$, proportional to the pump power. This is the fine pressure tuning referred to in the main text, which re-optimises the gain at each pump power level without any mechanical adjustment.

\subsection{Simple numerical estimation of phase matching and parametric
gain}\label{app:D2}

While Eq.~\eqref{eq:density} in the main text provides a simple relation to estimate the gas density, a better estimate could be gained by solving a set of coupled-wave equations of the complex normalised amplitudes $A_{p, s, i} = \sqrt{P_{p, s, i}}$, where $P$ denotes the peak power of each field. These equations can be written as,

\begin{align}
\frac{dA_p}{dz} &=
\frac{i n_2 \omega_p}{c}\left(
f_{pp}|A_p|^2 + 2f_{ps}|A_s|^2 + 2f_{pi}|A_i|^2
\right) A_p
+ 2i \frac{n_2 \omega_p}{c} f_{psi} A_p^* A_s A_i e^{i\Delta\beta z}
- \frac{\alpha_p}{2} A_p
\\[12pt]
\frac{dA_s}{dz} &=
\frac{i n_2 \omega_s}{c} \left(
f_{ss}|A_s|^2 + 2f_{sp}|A_p|^2 + 2f_{si}|A_i|^2
\right) A_s
+ i \frac{n_2 \omega_s}{c} f_{spi} A_i^* A_p^2 e^{-i\Delta\beta z}
- \frac{\alpha_s}{2} A_s
\\[12pt]
\frac{dA_i}{dz} &=
\frac{i n_2 \omega_i}{c} \left(
f_{ii}|A_i|^2 + 2 f_{ip}|A_p|^2 + 2f_{is}|A_s|^2
\right) A_i 
+ i \frac{n_2 \omega_i}{c} f_{ips}A_s^* A_p^2 e^{-i\Delta\beta z}
- \frac{\alpha_i}{2} A_i
\label{eq:coupled_eqns}
\end{align}

Where $f_{jk}$ and $f_{jklm}$ are spatial mode overlap integrals. We assume a single-mode gas-filled fibre in which all fields propagate in the same spatial mode, such that $f_{jk}=f_{jklm}=1$. Propagation loss is neglected in the gain calculations.

\begin{figure}[htb]
  \centering
  \includegraphics[width=0.55\linewidth]{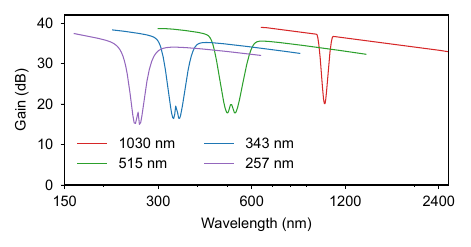}
  \caption{Simulated FWM  gain profiles for pumping at 1030, 515, 343, and 257\,nm using the parameter sets listed in Table~\ref{tab:fwm-parameters}. For each signal wavelength, the gas pressure was numerically optimised to maximise the output power by solving the coupled-wave equations~\eqref{eq:coupled_eqns}.}
  \label{fig:D_gain}
\end{figure}

The coupled equations are integrated numerically along the fibre length $L$ using an adaptive Runge–Kutta method. The input signal peak power was set to $10^{-4}$ of the pump peak power, with no idler at the fibre input. For each signal wavelength, the gas pressure was optimised numerically by solving the coupled-wave equations and maximising the power reached along the fibre. At this optimum pressure, the signal gain was calculated as

\begin{equation}
G_{s} = \frac{P_s(\max)}{P_s(0)}    
\end{equation}
where $P_s(\max)$ is the maximum signal power reached during propagation. The linear phase matching and the nonlinear refractive index $n_2$ were calculated assuming a simple capillary model for the fibre. For shorter pump wavelengths, the case \SI{515}{\nano\meter} was used as the reference for scaling the fibre parameters. From Eq.~\eqref{eq:rholpm}, at fixed relative detuning, the linear phase-matching density scales as \(\rho_{\mathrm{LPM}}\propto a^{-2}\omega_p^{-4}\). Maintaining the same phase-matching density therefore requires the core radius to scale as \(\omega_p^{-2}\). The pump peak power was scaled with the core area to keep the peak intensity fixed, such that \(P_p\propto a^2\). The fibre length was then adjusted to keep \(\gamma P_pL\) fixed relative to the \SI{515}{\nano\meter} case. Since \(\gamma\propto\rho_{\mathrm{LPM}}\omega_p/a^2\) and \(P_p\propto a^2\),
the required fibre length scales as \(L\propto\omega_p^{-1}\). The parameters used in the gain calculations are summarised in Table~\ref{tab:fwm-parameters}. The signal-wavelength range was chosen to span the maximum FWM bandwidth supported within the fundamental guidance band of an AR-HCF optimised for each pump wavelength. The fundamental band was taken to extend from the first resonance frequency $\omega_{\mathrm{res},1}$ to $\omega_{\mathrm{res},1}/4$, and the pump was placed at the centre of this window in frequency to maximise the available symmetric detuning for degenerate FWM. The corresponding resonator wall thicknesses required to support these
fundamental guidance bands are also listed in
Table~\ref{tab:fwm-parameters}. Figure~\ref{fig:D_gain} shows the calculated gain factors.

\begin{table}[h]
    \centering
    \begin{tabular}{ccccccc}
        \toprule
        \(\lambda_p\) (nm) &
        Gas &
        $P_p$ (MW) &
        \(d\) (\textmu m) &
        \(L\) (cm) &
        \(\lambda_s\) (nm) &
        Optimal wall thickness (nm) \\
        \midrule
        1030 & Kr & 3.30  & 32.0 & 55.0 & 644--2575 & $\sim$300 \\
        515  & Ar & 13.75 & 32.0 & 45.0 & 322--1288 & $\sim$150 \\
        343  & Ar & 2.70  & 14.2 & 30.0 & 214--858  & $\sim$95  \\
        257  & He & 0.85  & 8.0  & 22.5 & 161--643  & $\sim$75  \\
        \bottomrule
    \end{tabular}
    \caption{Parameter set used for the FWM gain calculations. The \SI{1030}{\nano\meter} and \SI{515}{\nano\meter} cases use the experimental conditions, while the \SI{343}{\nano\meter} and \SI{257}{\nano\meter} cases are scaled from the \SI{515}{\nano\meter} system}
    \label{tab:fwm-parameters}
\end{table}

This scaling provides a consistent way to map the operating conditions from one system to another. Similar gain factors can be obtained with different combinations of core size, pump power, fibre length, gas pressure, and seed level after re-optimisation. Likewise, the wavelength range considered here is not a fundamental limit on the accessible FWM bandwidth. As demonstrated in the \SI{515}{\nano\meter}-pumped experiment, the signal and idler can extend across separate antiresonant guidance bands.

\subsection{AR-HCF dispersion and gain}
\label{sec:ARF_loss_and_gain}
\begin{figure}[tbh]
\centering
\includegraphics[width=0.95\textwidth]{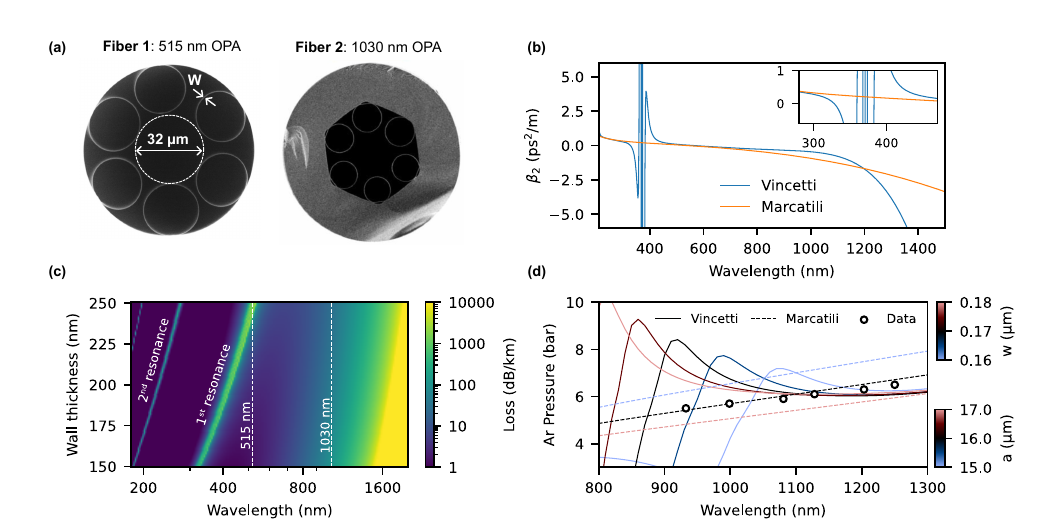}
\caption{\textbf{Structural, dispersion, loss, and phase-matching properties of the fibres used in this work.}
(a) Microscopic images of the two fibres: Fibre 1, used in the \SI{515}{\nano\meter}–pumped HOPA, and Fibre 2, used in the \SI{1030}{\nano\meter}–pumped HOPA. (b) Calculated dispersion of Fibre 1 using the simple Marcatili model for a hollow capillary fibre and the Vincetti model for hollow-core tube lattice fibre. The two models show good agreement away from the resonance bands and the upper edge of the fibre guidance window. (c) Calculated loss as a function of the resonance tube wall thickness, based on the Vincetti model. (d) Calculated FWM (pump at \SI{515}{\nano\meter}) linear phase-matching curves using both the Marcatili and Vincetti models.}\label{fig14}
\end{figure}

In this work, we used two anti-resonant hollow-core fibres, denoted Fibre 1 (515 nm-pumped HOPA) and Fibre 2 (1030 nm-pumped HOPA). Both fibres have a core diameter of \SI{32}{\micro\meter} and a single ring of six resonators, as illustrated by microscopic images in Figure \ref{fig14} (a). The resonator wall thickness is \SI{175\pm 10}{\nano\meter} for Fibre 1 and \SI{230\pm 10}{\nano\meter} for Fibre 2. Using $\lambda_{\text{res}}=2t\sqrt{n^2-1}$, the nominal wall thickness of Fibre 1 corresponds to a first resonance near \SI{380}{\nano\meter}. However, experimentally, the central wavelength of the resonance band was observed at approximately \SI{390}{\nano\meter}, slightly shifted from the value predicted using the nominal wall thickness and within the expected manufacturing tolerance. 
The propagation loss was calculated using the empirical models in \cite{Vincetti2016-vl,Vincetti2019-oq} for a \SI{32}{\micro\meter} core diameter and resonator wall thicknesses ranging from \SI{150}{\nano\meter} to \SI{250}{\nano\meter}. The calculated loss is shown in Fig.~\ref{fig14}(c).

The fibre dispersion (\(\beta_2\)) was calculated using the Vincetti antiresonant-fibre model and the Marcatili capillary model, as shown in Fig.~\ref{fig14}(b). Away from the resonance bands, the Marcatili model approximates the dispersion of the AR-HCF. We compared the two models against the experimental results by calculating the FWM phase-matching pressure from each dispersion model. The coupled-wave equations were solved using the dispersion from both models to calculate the optimum argon pressure for each signal wavelength, as shown in Fig.~\ref{fig14}(d). For the Vincetti model, the core diameter was fixed at \SI{32}{\micro\meter} while the resonator wall thickness was varied; for the Marcatili model, the core diameter was varied.

\begin{figure}[tbh]
\centering
\includegraphics[width=0.5\textwidth]{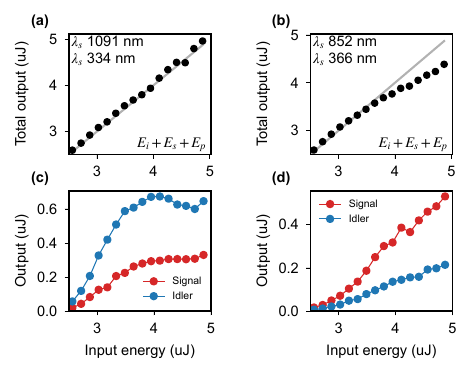}
\caption{Measured HOPA total output energy (sum of depleted pump, amplified signal, and generated idler) is shown as a function of increasing coupled pump energy for two signal/idler pairs: The idler (a) in the middle of the guidance band and (b) near the first resonance of Fibre 1. Grey linear trends indicate the expected scaling in the absence of resonance-induced losses. Panels (c) and (d) show the idler and signal energies corresponding to (a) and (b), respectively. Near resonance (d), the idler energy is lower than the signal energy, even though it is expected to exceed it.}\label{fig15}
\end{figure}

\textbf{Resonance effect.} As the idler wavelength approaches the resonance band, its propagation loss increases. Therefore, part of the energy transferred from the pump to the idler is lost during propagation, and the total measured output energy becomes lower than the coupled pump energy. At higher pump energies, more energy is transferred to the idler close to the resonance, where the loss is higher. This causes the total output energy to deviate from the expected linear scaling as shown in Fig.~\ref{fig15}. Theoretically, in FWM, signal and idler photons are generated in pairs. Since the idler has the shorter wavelength (and therefore the higher photon energy), the idler pulse energy is expected to be higher than the signal pulse energy. Close to the fibre resonance, however, the measured idler energy is not only lower than the expected signal--idler energy ratio, but can also become lower than the signal energy itself. Experimentally, the wavelength of the maximum gain measured at each pressure was taken as an estimate of the corresponding phase-matched wavelength. Over the \SIrange{900}{1250}{\nano\meter} signal range, the experimental pressure--wavelength trend is approximated by the Marcatili prediction for a \SI{32}{\micro\meter} core diameter.

\section{Temporal characterisation and Amplification Simulations}
\label{sec:temporal}
\subsection{515 nm Pumped HOPA}
\label{sec:temporal515}
\textbf{Signal Pulses characterisation: }The amplified seed pulses were characterised using a custom-built split-mirror second-harmonic frequency-resolved optical gating (SHG-FROG) setup with a \SI{10}{\micro\meter}-thick BBO crystal. The pump and the idler were filtered from the signal using two \SI{1}{mm}-thick long-pass filters with cut-on wavelengths at \SI{400}{nm} and \SI{600}{nm}. Dispersion introduced by the filters and the optical path was small and was accounted for by back-propagating the retrieved field to the AR-HCF output.
Figure \ref{fig17} shows the measured and retrieved SHG-FROG traces corresponding to the temporal and spectral profiles presented in Fig.~\ref{fig3} of the main text, together with the retrieval error and the spectral phase.
\renewcommand{\thefigure}{E\arabic{figure}}
\setcounter{figure}{0}

\begin{figure}[tbh]
\centering
\includegraphics[width=0.95\textwidth]{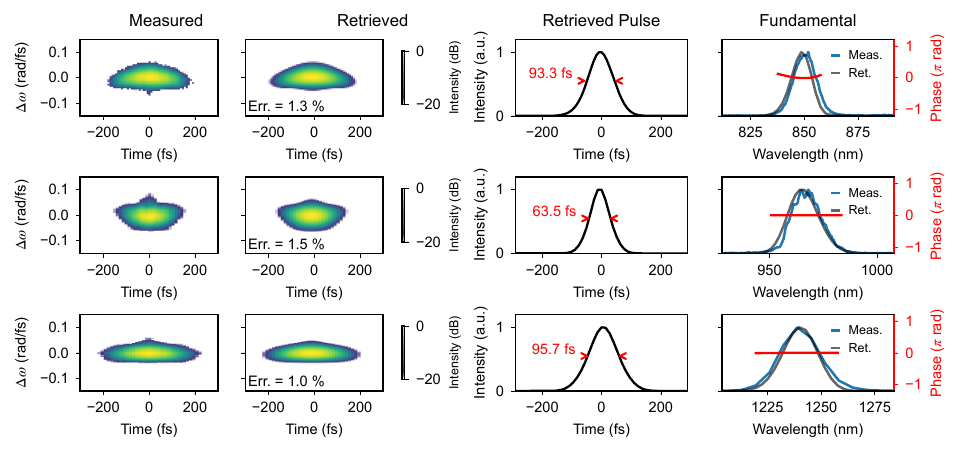}
\caption{\textbf{Characterisation of the signal across the tunability range using SHG-FROG (515-nm pump).} The traces were recorded at the optimal gas pressure for each measured signal, corresponding to the temporal characterisation shown in Fig.~\ref{fig3}(c,e) of the main text (5.5, 5.9, and 6.5 bar from top to bottom). The first column shows the measured SHG-FROG traces, the second column the retrieved traces with the corresponding retrieval error, the third column the retrieved temporal profiles, and the fourth column the measured and retrieved spectra with the retrieved spectral phase.
}\label{fig17}
\end{figure}

\begin{figure}[h]
\centering
\includegraphics[width=0.95\textwidth]{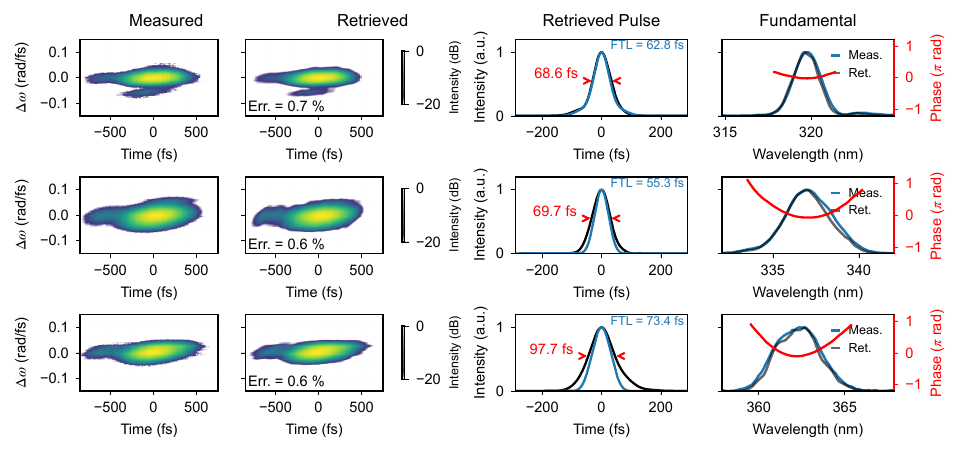}
\caption{\textbf{Characterisation of the UV idler across the tunability range using DFG-XFROG}. The traces were recorded at the optimal gas pressure for each measured idler, corresponding to the temporal characterisation shown in Fig.~\ref{fig3}(d,f) of the main text (6.5, 5.9, and 5.5 bar from top to bottom). The first column shows the measured FROG traces, the second column the retrieved FROG traces with the retrieval error, the third column the back-propagated temporal profiles at the AR-HCF output with the transform-limited pulses, the fourth column the measured and retrieved spectra with the retrieved spectral phase.
}\label{fig16}
\end{figure}

\textbf{Idler Pulses characterisation: } The idler pulses were characterised using a custom-built difference-frequency generation (DFG) XFROG setup with a \SI{10}{\micro\meter}-thick BBO crystal. A \SI{1030}{\nano\meter} pulse was used as the gate, generating the DFG signal in the visible spectral range. The pump and the signal were filtered from the idler using a \SI{400}{\nano\meter} long-pass filter followed by a \SI{500}{\nano\meter} short-pass filter.
Figure~\ref{fig16} shows the measured and retrieved DFG-XFROG traces of the idler pulses of Fig.~\ref{fig3}, together with the retrieved pulse back-propagated to the AR-HCF output and its corresponding FTL temporal profile.

\subsection{1030 nm Pumped HOPA}
\label{sec:temp1030}
Both the signal and generated idler were characterised using SHG-FROG with a \SI{10}{\micro\meter} BBO crystal. For each wavelength band, we optimised the pressure, seed coupling, and pump energy to maximise the signal/idler under test. The characterised band was spectrally filtered using a \SI{1100}{\nano\meter} long pass filter for the idler and \SI{950}{\nano\meter} short pass filter for the signal.

\begin{figure}[tbh]
\centering
\includegraphics[width=\textwidth]{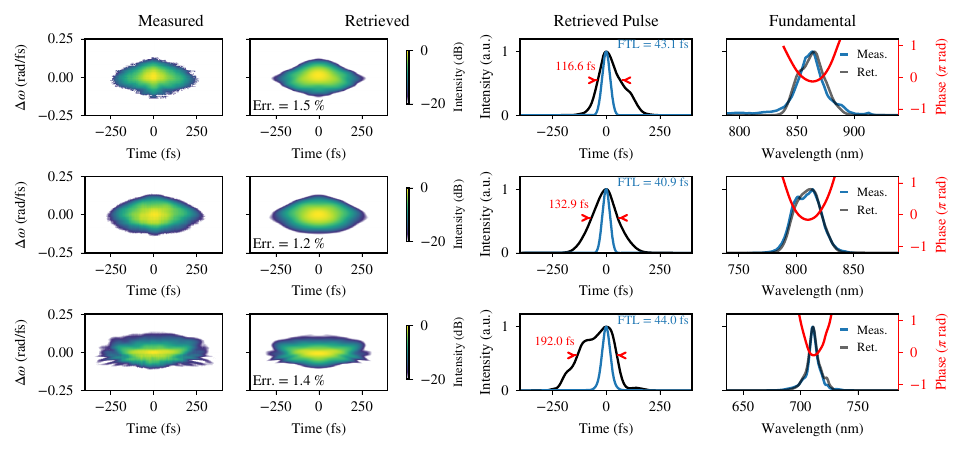}
\caption{\textbf{Signal temporal characterisation} across the tunability range using SHG-FROG (1030-nm pump). The traces were measured at Krypton pressures of 33, 35, and 41 bar, recorded just below the saturation level. Each row shows the measured and retrieved FROG traces with the retrieval error, the reconstructed temporal profile together with the transform-limited duration, and the measured and retrieved spectra with the retrieved spectral phases.}\label{fig20}
\end{figure}

\begin{figure}[tbh]
\centering
\includegraphics[width=\textwidth]{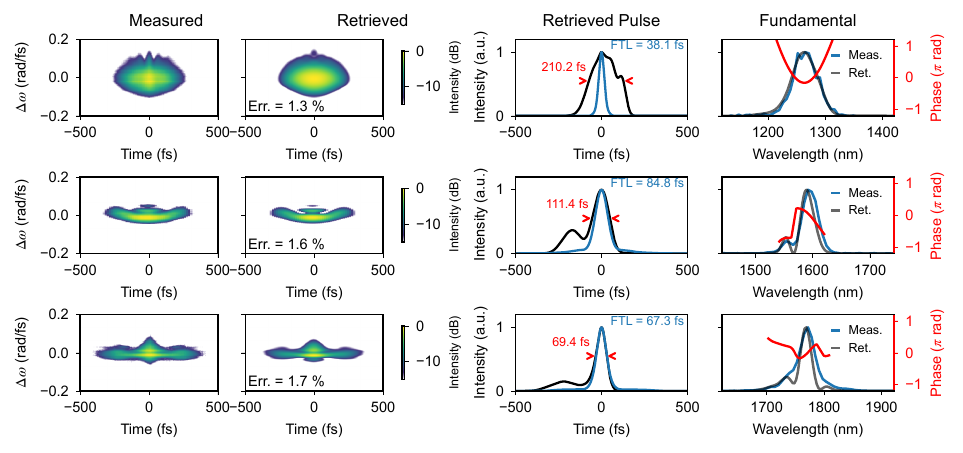}
\caption{\textbf{Idler temporal characterisation} across the tunability range using SHG-FROG (1030-nm pump). The traces were measured at Krypton pressures of 33, 38, and 42 bar, recorded just below the saturation level. The FROG traces and the corresponding fundamental spectra were collected using two different spectrometers. Each row shows the measured and retrieved FROG traces with the retrieval error, the reconstructed temporal profile together with the transform-limited duration, and the measured and retrieved spectra with the retrieved spectral phases.}\label{fig21}
\end{figure}

The measured and retrieved SHG-FROG traces are shown in Figs.~\ref{fig20} and \ref{fig21} for the signal and idler, respectively. Both outputs are mostly positively chirped across the measured tuning range. The retrieved idler pulse durations range from \SI{67}{\femto\second} to \SI{209}{\femto\second}, with corresponding transform-limited durations between \SI{36}{\femto\second} and \SI{83}{\femto\second}. For the signal, the retrieved pulse durations range from \SI{116}{\femto\second} to \SI{192}{\femto\second}, with transform-limited durations of \SI{39}{\femto\second} to \SI{44}{\femto\second}. 
Signal measurements were performed at \SI{33}{\bar}, \SI{35}{\bar}, and \SI{41}{\bar}, and idler measurements at \SI{33}{\bar}, \SI{38}{\bar}, and \SI{42}{\bar}. 

Compared with the \SI{515}{\nano\meter}-pumped HOPA, the \SI{1030}{\nano\meter} pump has a longer pulse duration (\SI{400}{\femto\second} compared with \SI{320}{\femto\second}), and the fibre dispersion varies more steeply over the relevant wavelength range at the core size and FWM pressures used.

\subsection{Amplification Simulations}

We numerically modelled the pulse amplification process in the gas-filled anti-resonant hollow-core fibre to benchmark the experimental results. The simulated supercontinuum described in section \ref{sec:ANDiSims} was used as the seed. By varying the relative delay between the pump and the seed, we amplified the desired wavelength region.

\begin{figure}[tbh]
\centering
\includegraphics[width=\textwidth]{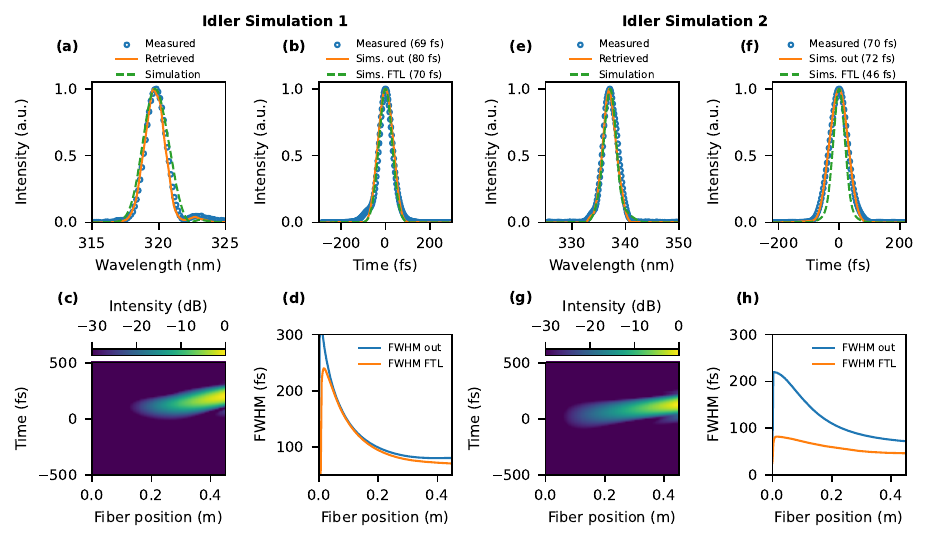}
\caption{\textbf{Simulation and measurement of idler pulses (515-nm pump).} Spectral (a) and temporal (b) profiles of the idler at \SI{320}{\nano\meter} (Simulation 1) with \SI{6.6}{\bar} of argon (\SI{6.5}{\bar} in experiment). The temporal profile retrieved from DFG-XFROG is compared with both the simulated output pulse and the corresponding transform-limited (TL) profile. The measured and retrieved spectra are shown together with the simulated spectrum. Simulated idler evolution along the fibre: (c) temporal evolution and (d) pulse duration (FWHM) of the simulated pulse as a function of fibre position, compared with the calculated TL FWHM. (e–h) Results for Simulation 2 at \SI{338}{\nano\meter} with \SI{5.8}{\bar} of argon (\SI{5.9}{\bar} in experiment), presented in the same format as (a–d).}\label{fig18}
\end{figure}

\begin{figure}[t]
\centering
\includegraphics[width=0.9\textwidth]{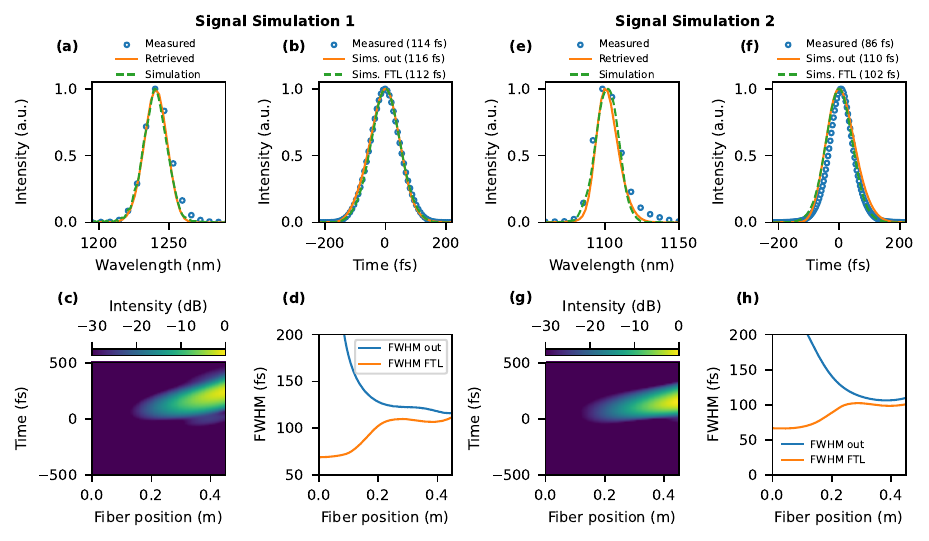}
\caption{\textbf{Simulation and measurement of signal pulses (515-nm pump).} Spectral (a) and temporal (b) profiles of the signal at \SI{1240}{\nano\meter} (Simulation 1) with \SI{6.61}{\bar} of argon (\SI{6.5}{\bar} in experiment). The temporal profile retrieved from SHG-FROG is compared with the simulated pulse output (the TL profile is not shown because the measured duration is already bandwidth-limited). The measured and retrieved spectra are shown together with the simulated spectrum. Simulated signal evolution along the fibre: (c) temporal evolution and (d) pulse duration (FWHM) of the simulated signal as a function of fibre position, compared with the corresponding transform-limited (TL) FWHM. (e–h) Signal at \SI{1100}{\nano\meter} (Simulation 2) with \SI{5.8}{\bar} of argon (\SI{5.9}{\bar} in experiment), presented in the same format as (a–d).}\label{fig19}
\end{figure}

In the \textbf{515-nm pumped HOPA}, the simulations used a fibre with a core diameter of \SI{32}{\micro\meter} and a length of \SI{45}{\centi\meter}, matching the experiment. The pump pulse was modelled as a \textit{sech} pulse with a duration of \SI{320}{\femto\second} centred at \SI{515}{\nano\meter}. For the seed, we used \SI{1.2}{\nano\joule} in the simulations, which corresponds to the seed energy coupled into the AR-HCF at a uniform coupling of \SI{40}{\percent} across the bandwidth, the maximum coupling per band that we were able to achieve experimentally.
Close to the resonance band, the fibre dispersion becomes very difficult to calculate because it requires detailed knowledge of the fibre's fine structure. To avoid this extra layer of complexity, we limited our simulations to signals at wavelengths longer than \SI{1000}{\nano\meter} and idlers at wavelengths shorter than \SI{340}{\nano\meter}. In this spectral range, the anti-resonant fibre can be approximated by a simple capillary model with a hollow core diameter of \SI{32}{\micro\meter}. As discussed in section \ref{sec:ARF_loss_and_gain}, the fibre also has negligible loss at these signal and idler wavelengths.
The experimental conditions were used as a starting point for the simulation, and we then scanned the surrounding parameter space: pressure, pump energy, and pump/seed delay. The amplified band is mainly determined by the pump/seed delay, so the scan range was limited to \SI{250}{\femto\second} for seed wavelengths close to the centre of the supercontinuum (near \SI{1030}{\nano\meter}), where the chirp is lower than at the edges and the amplified band position is therefore more sensitive to small timing changes. Near the edge of the supercontinuum (higher chirp), a broader scan of up to \SI{500}{\femto\second} was performed. The pressure and pump energy, measured using a pressure gauge and an energy meter, carry some uncertainty, which justifies scanning these values around the nominal experimental settings. 
To identify the best agreement between simulation and experiment, we quantified the similarity of the spectra by computing the distance between the normalised intensity curves, $d = \sqrt{\sum_{i}\left(I\lambda_{i}^{exp}- I\lambda_{i}^{sims}\right)^{2}}$ and selected the parameter set corresponding to the minimum distance.
We compared the simulated results with experimental data for two idler cases (Figure \ref{fig18}) and two signal cases (Figure \ref{fig19}). The simulations and experiments agree in both the spectral and temporal domains. For the signals, the simulations reproduce nearly transform-limited pulses, with durations and spectral shapes closely matching the experimental results. For the idlers, the simulations capture both the experimentally observed transform-limited pulse at \SI{320}{\nano\meter} and the chirped output pulse at \SI{338}{\nano\meter}. The retrieved pulse durations were \SI{72}{\femto\second} in the simulations compared with \SI{70}{\femto\second} in the measurements, corresponding to Fourier-limited durations of about \SI{50}{\femto\second}. The simulations were matched to the measurements on normalised spectra. The simulated spectral gain at these points is lower than the measured one by about 10 dB. The temporal profile evolution and the FWHM dynamics along the fibre are shown in the simulations, illustrating how the pulses evolve through the fibre length.
Small deviations between the experimental and simulated pressures or pump energies were necessary to reproduce the results, but these differences fall well within the experimental uncertainty. For example, in the case of Idler 1, the simulation used a pressure of \SI{6.61}{\bar}, while the experiment used \SI{6.5}{\bar}, corresponding to a deviation of only \SI{1.7}{\percent}; here, the pump energy was identical to the experimental value. In the case of Idler 2, the simulation used \SI{3.2}{\micro\joule} compared with \SI{3.0}{\micro\joule} in the experiment, a deviation of about \SI{6.3}{\percent}.

\begin{figure}[t]
\centering
\includegraphics[width=0.9\textwidth]{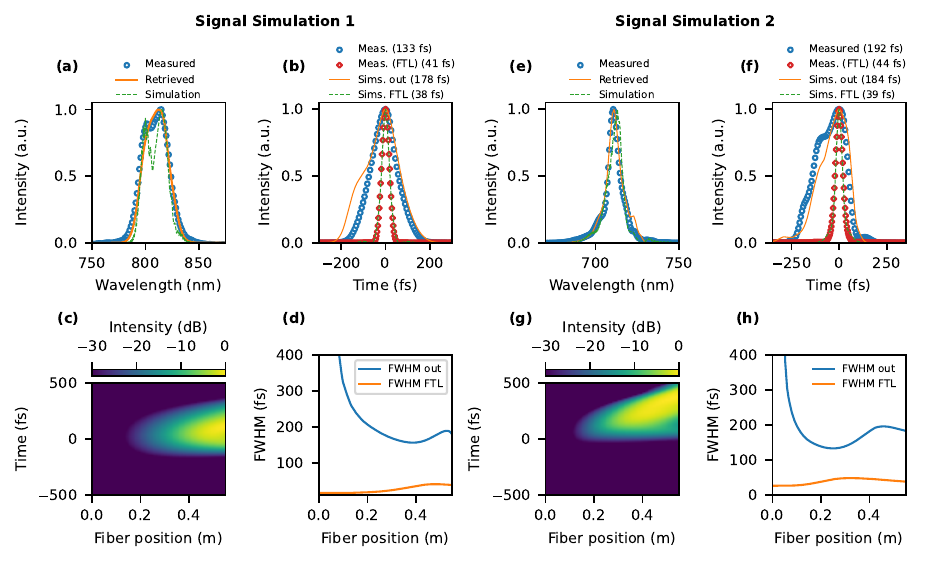}
\caption{\textbf{Simulation and measurement of signal pulses (1030-nm pump).} Spectral (a) and temporal (b) profiles of the signal at \SI{810}{\nano\meter} (Simulation 1) with \SI{36.25}{\bar} of krypton (\SI{35}{\bar} in experiment). The temporal profile retrieved from SHG-FROG is compared with the simulated output pulse. The measured and retrieved spectra are shown together with the simulated spectrum. Simulated signal evolution along the fibre: (c) temporal evolution and (d) pulse duration (FWHM) of the simulated signal as a function of fibre position, compared with the corresponding transform-limited (TL) FWHM. (e–h) Signal at \SI{710}{\nano\meter} (Simulation 2) with \SI{40.5}{\bar} of krypton (\SI{41}{\bar} in experiment), presented in the same format as (a–d).}\label{fig22}
\end{figure}

\begin{figure}[tbh]
\centering
\includegraphics[width=0.9\textwidth]{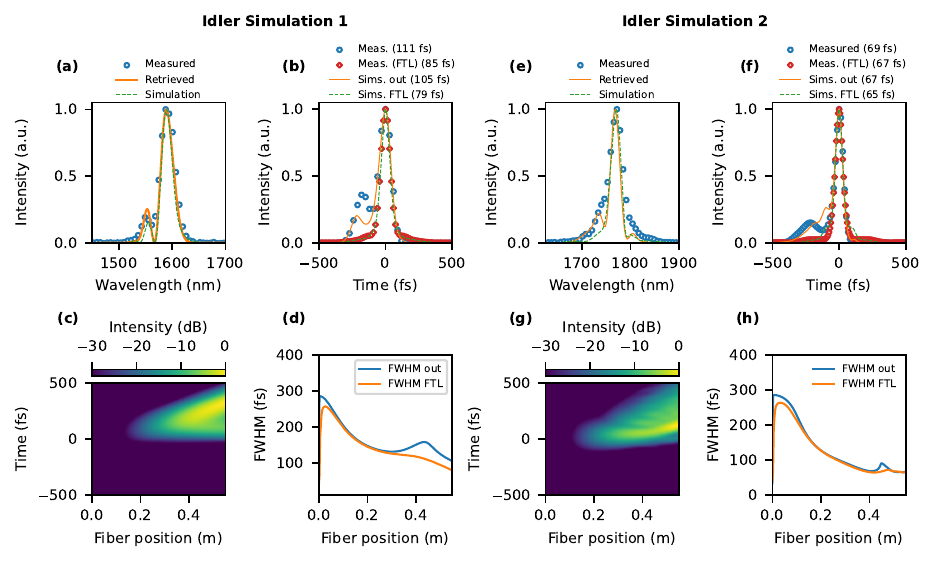}
\caption{\textbf{Simulation and measurement of idler pulses (1030-nm pump).} Spectral (a) and temporal (b) profiles of the idler at \SI{1600}{\nano\meter} (Simulation 1) with \SI{38.1}{\bar} of krypton (\SI{38}{\bar} in experiment). The temporal profile retrieved from SHG-FROG is compared with the simulated output pulse. The measured and retrieved spectra are shown together with the simulated spectrum. Simulated idler evolution along the fibre: (c) temporal evolution and (d) pulse duration (FWHM) of the simulated idler as a function of fibre position, compared with the corresponding transform-limited (TL) FWHM. (e–h) Idler at \SI{1780}{\nano\meter} (Simulation 2) with \SI{42.6}{\bar} of krypton (\SI{41}{\bar} in experiment), presented in the same format as (a–d).}\label{fig23}
\end{figure}

We also simulated \textbf{the 1030-nm-pumped HOPA}, using the high-energy supercontinuum case from Section~\ref{sec:ANDiSC} as the seed. To avoid overlap between the pump and the seed spectrum and to remove other unwanted components, we applied a short-pass filter at \SI{950}{\nano\meter} (as in the experiment) to the seed field in the frequency domain. After filtering, the coupled seed pulse energy was set to \SI{1}{\nano\joule}, corresponding to about \SI{3.7}{\pico\joule\per\nano\meter} on average over 650--950 nm, consistent with the experiment. The fibre parameters were a \SI{32}{\micro\meter} core diameter and a length of \SI{55}{\centi\meter}. The pump was modelled as a \textit{sech} pulse of \SI{400}{\femto\second} duration centred at \SI{1030}{\nano\meter}. The chosen duration corresponds to our SHG-FROG measurement of the pump pulse directly before the input window of the gas cell.
We simulated two signal and two idler cases. Signals close to the \SI{950}{\nano\meter} filter edge were avoided, since accurately modelling them would require accounting for the filter's detailed spectral and temporal effects. As in the \SI{515}{\nano\meter} case, the experimental parameters were used as the starting point, and we scanned pressure, pump energy, and pump/seed delay within the measurement uncertainties. The best matches were identified using the same spectral distance metric defined above. Good agreement with experiment (Figure \ref{fig22}) was obtained for signals at \SI{810}{\nano\meter} and \SI{710}{\nano\meter}, at pressures of \SI{36.25}{\bar} and \SI{40.5}{\bar}, respectively. The corresponding experimental values were \SI{35}{\bar} and \SI{41}{\bar}. These small differences lie within the pressure gauge's uncertainty. The two tested signal cases correspond to the first and third SHG-FROG traces shown in Figure \ref{fig20}. 
Both signal and idler simulations reproduce the chirped output pulses observed in the experiment (Figs.~\ref{fig22} and \ref{fig23}). The simulated bandwidths are similar to the measured ones, giving comparable transform-limited durations. The pump energies required to reproduce the measurements were systematically lower than the experimentally recorded values. The measured energy includes contributions that do not take part in the amplification. The largest is probably pre- and post-pulses of the pump laser, which the power meter records but which do not overlap the seed in time. A weak reflection from the second surface of the \SI{950}{\nano\meter} short-pass filter also adds to the measured energy. In the simulations, we only include the energy that drives amplification.

The pump energy that drives the nonlinear interaction was determined independently of the parametric gain. Spectra of the pump alone, without seed, were recorded as a function of pump energy. Their broadening by self-phase modulation was compared with simulations of the pump alone. The comparison is consistent with an unchirped pump pulse of \SI{360}{\femto\second} to \SI{400}{\femto\second} that carries about 0.7 of the measured energy. This is consistent with the lower pump energies required by the amplification simulations. 
The parameter scan in both configurations was mainly used to achieve the best spectral agreement with the experiment. Within the scanned ranges, the pulse dynamics were consistent: in the \SI{515}{\nano\meter} case, the signals always yielded nearly transform-limited pulses, while in the 1030-nm case, both the signals and idlers consistently exhibited chirped outputs. After identifying the best spectral agreement, we then compared the corresponding temporal profiles, which also showed good agreement between simulation and experiment.

\newpage

\begin{figure}[tbh]
\centering
\includegraphics[width=\textwidth]{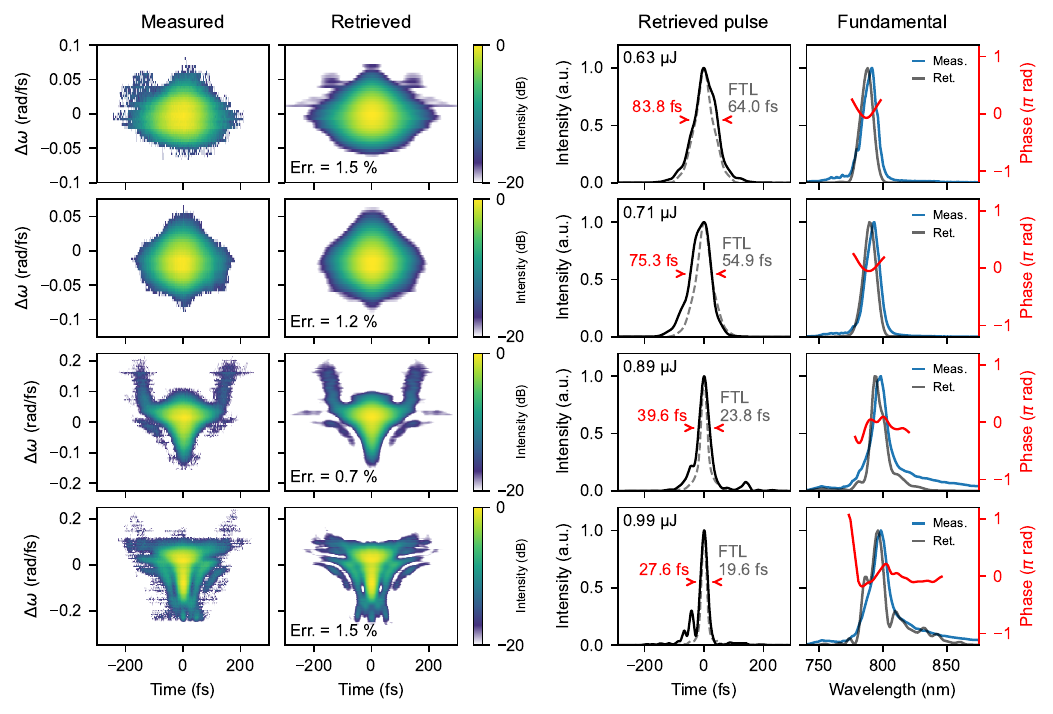}
\caption{\textbf{SHG-FROG characterisation of the directly compressed signal from the 1030\,nm-pumped HOPA}. Measured and retrieved SHG-FROG traces (first and second columns), retrieved temporal intensity profiles (third column), and corresponding measured and retrieved spectra and spectral phases (fourth column), for pump energies of \SI{0.63}{\micro\joule}, \SI{0.71}{\micro\joule}, \SI{0.89}{\micro\joule}, and \SI{0.99}{\micro\joule} (top to bottom). The retrieved pulse duration decreases from \SI{83.8}{\femto\second} to \SI{27.6}{\femto\second} with increasing pump energy. Dashed curves represent the transform-limited temporal profiles, and the retrieval errors are indicated for each measurement.}\label{fig:FROG_traces_comp_sig}
\end{figure}

\subsection{Pulse duration against pump energy at fixed pressure}
\label{sec:compression}
\begin{figure}[tbh]
\centering
\includegraphics[width=\textwidth]{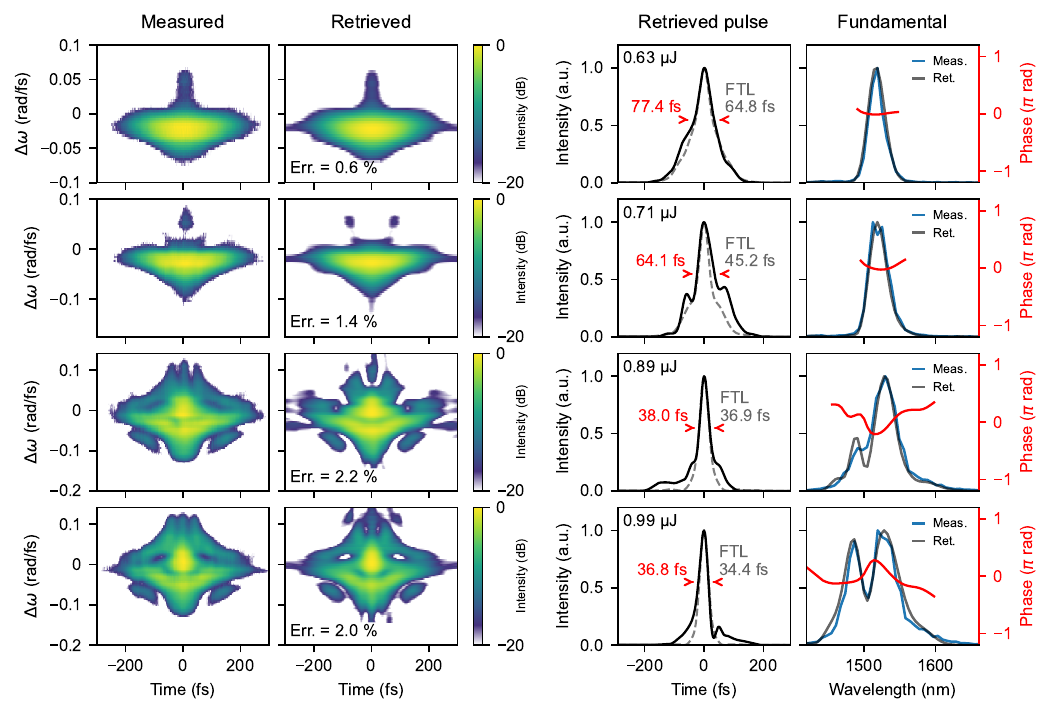}
\caption{\textbf{SHG-FROG characterisation of the directly compressed idler from the 1030\,nm-pumped HOPA}. Measured and retrieved SHG-FROG traces (first and second columns), retrieved temporal intensity profiles (third column), and corresponding measured and retrieved spectra and spectral phases (fourth column), for pump energies of \SI{0.63}{\micro\joule}, \SI{0.71}{\micro\joule}, \SI{0.89}{\micro\joule}, and \SI{0.99}{\micro\joule} (top to bottom). The retrieved pulse duration decreases from \SI{77.4}{\femto\second} to \SI{36.8}{\femto\second} with increasing pump energy. Dashed curves represent the transform-limited temporal profiles, and the retrieval errors are indicated for each measurement.}\label{fig:FROG_traces_comp_id}
\end{figure}

The signal and idler of the 1030 nm-pumped HOPA were characterised by SHG-FROG at 39.2 bar of krypton for pump energies between 0.63 and 0.99\,\textmu J at the fibre input. The pump--seed delay was set to amplify the 790--800 nm part of the seed, on the long-wavelength side of the gain maximum. The measured and retrieved FROG traces corresponding to the pulse durations presented in Fig.~\ref{fig:compression} of the main text are shown in Figs.~\ref{fig:FROG_traces_comp_sig} and \ref{fig:FROG_traces_comp_id} for the signal and idler, respectively, together with the retrieved temporal profiles and spectra for each pump energy. The reported pulse durations include the dispersion accumulated through \SI{7}{\milli\meter} of fused silica and \SI{2.3}{\meter} of air between the fibre output and the FROG, corresponding to \SI{+302}{\femto\second\squared} at \SI{800}{\nano\meter} and \SI{-142}{\femto\second\squared} at \SI{1515}{\nano\meter}. The transform-limited durations were calculated from the retrieved spectra.

The signal and idler traces were recorded in separate sessions. For the idler session the pump--seed delay was re-adjusted to reproduce the signal spectra of the signal session. The idler spectra of that session were nevertheless centred about 20 nm to the blue of those recorded with the signal. The two sessions are therefore close but not identical operating states. The residual group-delay dispersion of the signal at the fibre output falls from about \SI{+1500}{\femto\second\squared} at 0.63\,\textmu J to about \SI{-240}{\femto\second\squared} at 0.99\,\textmu J.

\section{Peak power of tunable ultraviolet sources}\label{sec:peakpower}
The comparison in Table~\ref{tab:peakpower} is restricted to wavelength-tunable sources that deliver the ultraviolet pulse without a compressor after the frequency conversion. Sources that use such a compressor are listed separately. The HOPA output has not been post-compressed, and a like-for-like comparison with those sources would require it. The duration and peak power of the HOPA output are suited to soliton self-compression in a second gas-filled anti-resonant fibre \cite{Belli:15}. Optical parametric chirped-pulse amplifiers are not included, because the HOPA uses neither a stretcher nor a compressor. The table also lists the repetition rate of each source. The dispersive-wave sources are pumped by pulses that have first been compressed to below 30 fs in a separate stage. The HOPA is pumped directly by the laser, at a peak power of about 12 MW.

\begin{table}[htbp]
\centering
\caption{Peak power of tunable ultraviolet femtosecond sources relative to the pump}
\label{tab:peakpower}
\footnotesize
\setlength{\tabcolsep}{2pt}
\begin{tabular}{p{2.9cm}p{1.2cm}p{1.4cm}p{1.3cm}p{0.9cm}p{1.4cm}p{1.4cm}}
\toprule
Source & $\lambda$ (nm) & Pump peak power & Output peak power & Ratio & Compressor after conversion & Repetition rate \\
\midrule
HOPA (this work)$^{a}$ & 337 & $\leq$ 11.6 MW & 7.4 MW & $\geq$ 0.63 & no & 1 MHz, in bursts \\
HOPA (this work)$^{a}$ & 363 & $\leq$ 11.1 MW & 4.3 MW & $\geq$ 0.38 & no & 1 MHz, in bursts \\
HOPA (this work)$^{a}$ & 320 & $\leq$ 11.6 MW & 3.2 MW & $\geq$ 0.27 & no & 1 MHz, in bursts \\
Dispersive wave \cite{Kottig2017} & 275 & 0.35 GW & 34 MW$^{b}$ & 0.10 & no & 1.92 MHz \\
Cascaded mixing in a crystal amplifier \cite{Lee2003} & 380--465 & 0.78 GW$^{c}$ & 45 MW & 0.06 & no & not stated \\
Four-wave amplification in bulk \cite{Darginavicius2009} & 330 & 0.94 GW & 52 MW$^{d}$ & 0.055 & no & not stated \\
Dispersive wave \cite{Reduzzi2023} & 352 & 6.8 GW$^{e}$ & 1.6 GW & $\geq$ 0.24 & no & 1 kHz \\
Dispersive wave \cite{Brahms2022} & 233 & 10 GW & 2.3 GW$^{f}$ & $\leq$ 0.23 & no & 50 kHz \\
Dispersive wave \cite{Brahms2019} & 218--375 & 17.9 GW & 4.1 GW$^{g}$ & 0.23 & no & 1 kHz \\
\midrule
Crystal amplifier \cite{Bradler2014-uv} & 395--640 & 19 MW & 24 MW & 1.2 & yes & 1 MHz \\
Crystal amplifier and doubling \cite{Ziegler1998} & 255--305 & 146 MW & 2.1 MW & 0.014 & yes & 250 kHz \\
\bottomrule
\end{tabular}

\vspace{2pt}
\raggedright\footnotesize
Peak powers are calculated as $0.94\,E/\tau$ from the reported energies and durations. The last column gives the highest repetition rate demonstrated.\\
$^{a}$ The pump peak power is calculated from the measured pump energy and a duration of 320 fs. The pump-only measurements indicate a longer pulse and a lower effective energy, so the pump peak power is an upper bound and the ratio is a lower bound.
$^{b}$ The duration was not measured. A duration of 15 fs is taken from the simulation in that work.
$^{c}$ The pump duration at 405 nm is not reported. The duration of the laser (90 fs) is used.
$^{d}$ The output duration was not measured. The pump duration (1 ps) is used.
$^{e}$ The largest coupled pump energy (70\,\textmu J) is used, so the ratio is a lower bound.
$^{f}$ The duration was not measured. The transform limit (3 fs) is used, so the ratio is an upper bound.
$^{g}$ The ultraviolet duration (2.5 fs) is from simulation.
\end{table}

\end{appendices}

\bibliography{HOPA_bibliography}%

\end{document}